\documentclass[a4paper,11pt]{article}
\pdfoutput=1

\usepackage{jheppub}

\IfFileExists{CJKutf8.sty}{\usepackage{CJKutf8}}{\def\BLZneedname{1}\NewDocumentEnvironment{CJK*}{m m +b}{\BLZauthorname}{}}
\usepackage{booktabs}
\usepackage{amsthm}
\usepackage{orcidlink}
\usepackage{lineno}

\hypersetup{hidelinks,pdfauthor={Ye Zhou},pdftitle={Jordan blocks of quantum KdV from resonant BLZ polynomials at c=-2}}
\numberwithin{equation}{section}

\theoremstyle{plain}
\newtheorem{theorem}{Theorem}[section]
\newtheorem{proposition}[theorem]{Proposition}
\newtheorem{lemma}[theorem]{Lemma}
\newtheorem{corollary}[theorem]{Corollary}

\theoremstyle{definition}

\theoremstyle{remark}

\title{Jordan blocks of quantum KdV from resonant BLZ polynomials at $c=-2$}

\author{Ye Zhou~(\begin{CJK*}{UTF8}{gbsn}周烨\end{CJK*})\,\orcidlink{0009-0004-7050-7736}}

\affiliation{Institute of Systems and Physical Biology, Shenzhen Bay Laboratory, Shenzhen 518055, China}
\emailAdd{ye.zhou.horizon@gmail.com (zhouye@szbl.ac.cn)}

\abstract{At the free-fermion point $c=-2$, distinct quantum KdV eigenstates can acquire the same Bazhanov--Lukyanov--Zamolodchikov (BLZ) polynomial at integer momentum. We recover the joint action of the local charges on each resonant Virasoro Verma sector, up to simultaneous similarity, from the Wronskian coefficients and their first momentum derivatives along the colliding branches. We obtain the exact size of the largest Jordan block at each level and integer momentum. It is the same for every higher charge and grows as the square root of the level at fixed momentum. Within each joint generalized eigenspace the longest chains of all higher charges end on its unique common eigenline. The line survives in the irreducible quotient precisely when the continued monic Wronskian has nonzero constant term. Otherwise the multiplicity of its zero at the origin gives the level of the deepest singular submodule containing the line. We classify all even rational extensions of the oscillator with trivial local monodromy away from the origin and prove the projected-eigenvector count conjectured by Masoero and Ruzza. On the first singular level at even momentum, we also determine exactly how many local charges this count requires.}


\begin{document}
\ifdefined\BLZneedname
  \newcommand{\BLZauthorname}{\IfFileExists{author-name.pdf}{\raisebox{-.35ex}{\includegraphics[height=2.05ex]{author-name.pdf}}}{\raisebox{-.12ex}{\resizebox{!}{1.68ex}{\hbox{\rule{0pt}{9.4bp}\pdfliteral{q .01 0 0 .01 0 .84 cm
160 762 m 160 469 l 160 279 147 86 38 -66 c 53 -77 l 211 73 224 293 224 470 c 224 733 l 798 733 l 798 29 l 798
13 793 6 773 6 c 752 6 647 14 647 14 c 647 -2 l 693 -8 720 -15 735 -27 c 748 -37 754 -55 757 -76 c 852 -67 863
-32 863 21 c 863 716 l 888 720 906 730 915 739 c 822 809 l 786 762 l 236 762 l 160 796 l h 462 705 m 462 597 l
285 597 l 293 567 l 462 567 l 462 447 l 264 447 l 272 419 l 727 419 l 740 419 750 424 752 434 c 722 462 674
500 674 500 c 631 447 l 524 447 l 524 567 l 703 567 l 717 567 726 572 729 583 c 700 610 654 643 654 643 c 615
597 l 524 597 l 524 673 l 544 676 551 684 553 696 c h 325 324 m 325 31 l 335 31 l 361 31 387 45 387 51 c 387
107 l 617 107 l 617 52 l 626 52 l 647 52 678 67 679 74 c 679 288 l 696 291 708 298 714 303 c 642 360 l 609 324
l 392 324 l 325 355 l h 387 136 m 387 295 l 617 295 l 617 136 l h f
1124 615 m 1108 615 l 1111 517 1078 446 1057 423 c 1005 375 1053 329 1099 372 c 1141 410 1150 496 1124 615 c h
1757 825 m 1664 836 l 1664 552 l 1623 518 1579 487 1537 461 c 1547 447 l 1587 464 1626 484 1664 507 c 1664 404
l 1664 360 1677 343 1742 343 c 1814 343 l 1930 343 1958 352 1958 379 c 1958 391 1954 397 1933 405 c 1930 538 l
1917 538 l 1907 483 1896 423 1890 410 c 1886 400 1882 399 1874 398 c 1865 397 1843 397 1816 397 c 1755 397 l
1730 397 1726 402 1726 415 c 1726 545 l 1798 593 1861 645 1904 691 c 1925 685 1934 689 1941 699 c 1855 749 l
1825 705 1779 655 1726 606 c 1726 801 l 1745 803 1755 813 1757 825 c h 1887 276 m 1845 222 l 1677 222 l 1677
307 l 1702 310 1711 319 1713 332 c 1614 344 l 1614 222 l 1350 222 l 1358 192 l 1614 192 l 1614 -79 l 1626 -79
l 1650 -79 1677 -65 1677 -57 c 1677 192 l 1939 192 l 1953 192 1963 197 1965 208 c 1935 237 1887 276 1887 276 c
h 1604 808 m 1503 840 l 1477 735 1418 574 1348 464 c 1362 454 l 1394 489 1425 530 1452 572 c 1452 305 l 1463
305 l 1487 305 1512 320 1513 325 c 1513 636 l 1530 639 1541 645 1544 654 c 1508 668 l 1532 712 1552 755 1567
792 c 1591 790 1600 797 1604 808 c h 1289 825 m 1190 836 l 1190 383 1212 110 1030 -66 c 1044 -83 l 1150 -4
1202 98 1227 229 c 1270 174 1312 100 1318 40 c 1385 -16 1440 137 1232 256 c 1243 321 1248 392 1250 472 c 1299
512 1352 564 1381 597 c 1400 591 1413 599 1417 607 c 1336 656 l 1319 619 1283 554 1251 502 c 1252 591 1252 689
1252 798 c 1276 801 1286 810 1289 825 c h f
       Q}\hspace{20bp}}}}}}
\fi

\renewcommand{\afterTocRuleSpace}{\clearpage}
\maketitle
\flushbottom

\section{Introduction}\label{Sec:Intro}
At level two of quantum Korteweg--de Vries (KdV) theory at $c=-2$, the partitions $(2)$ and $(1,1)$ have different Bazhanov--Lukyanov--Zamolodchikov (BLZ) polynomials at generic momentum $\beta$. At $\beta=0$ both become $z^2$. What remains of the two states? In the Virasoro Verma basis $(L_{-2}|h\rangle,L_{-1}^2|h\rangle)$, the charge $I_3$ takes the form \cite[Section~7.3]{MR2026}

\begin{equation}\label{eq:introjordan}
 I_3=\tfrac{225}{64}\,\mathbf 1+J,\qquad
 J=\begin{pmatrix}-3&-3/2\\6&3\end{pmatrix},\qquad J^2=0 .
\end{equation}
The rank-one matrix $J$ leaves a single eigenline, its kernel, and this line projects to zero in the irreducible quotient. The two polynomial branches still differ to first order. Their momentum derivatives are $-6z$ for the row and $6z$ for the column. These slopes give the matrix polynomial $z^2\mathbf 1-2zJ$ on the two-dimensional space. We show that first derivatives suffice even when the Jordan blocks have arbitrary length.

The local integrals of motion of conformal field theory enter the asymptotic expansions of the transfer and $Q$ operators of quantum KdV \cite{BLZ1996,BLZ1997,BLZ1999}. Their free-fermion realization at $c=-2$ goes back to \cite{SasakiYamanaka1988,DMS1992}. The correspondence between ordinary differential equations and integrable models (ODE/IM) identifies the spectral data of these operators with those of a Schr\"odinger equation \cite{DoreyTateo1999a,DoreyTateo1999b,BLZ2001,BLZ2003,DDT2007}. For excited states its potential carries additional apparent poles. The existence and counting of such potentials at large momentum were studied in \cite{ContiMasoero2021,ContiMasoero2023}. At $c=-2$, Masoero and Ruzza solved the functional relations for the two nonresonant $Q$ operators, constructed the rational extensions by Laguerre Wronskians, and diagonalized the first three local charges in the free-field representation \cite{MR2026}.

Two questions in that work meet at the collision. On the ODE side the intrinsic definition prescribes local monodromy at the nonzero poles. Does it allow more rational potentials than the Wronskian construction? On the conformal side a Schur basis still diagonalizes the Fock-space charges at integer momentum, but the free-field map can lose rank. Which genuine Verma eigenvectors survive projection? We prove the intrinsic classification of even rational oscillators (Theorem~\ref{th:classification}) and the projected-eigenvector count (Corollary~\ref{cor:count}). These answer Conjectures~5.14 and~7.10 of \cite{MR2026}, respectively.

To see what labels a collision, choose the nonnegative representative of the momentum and pair each fermion site with its reflection about the origin. The charges measure the occupation difference in each reflected pair. A full pair and an empty pair both have difference zero. If $j$ of the $g$ pairs with zero difference are empty, $\binom gj$ branches meet. They share a single Verma eigenline. Filling the vacancies locates that line in the singular-vector chain. On the ODE side the same operation moves Laguerre seeds between two lists and extracts a power of $z$ equal to the level of the corresponding highest vector (Theorem~\ref{th:res}).

The largest Jordan block of each higher charge on this sector has size $j+1$. The first derivatives of the Wronskian coefficients are functions on the colliding branches. Their pointwise products determine a graded algebra whose dual carries all the charge matrices, up to simultaneous similarity (Theorem~\ref{th:slice} and Corollary~\ref{cor:firstslopes}). Its degree-one part counts the charges needed to isolate the common eigenline. On the first singular level at even momentum $m$, the projected count requires exactly $|m|/2+1$ successive higher charges, beginning with $I_3$ (Corollary~\ref{cor:cutoff}).

The power sums $S_k$ of the polynomial roots admit a triangular expansion in local charge eigenvalues. In the normalization of \cite[(7.7)--(7.8)]{MR2026},
\[
 S_k=\frac{2^k\mathcal C_{2k}}{k+1}\,\mathcal I_{2k+1}
 +\mathcal R_k(\mathcal I_1,\ldots,\mathcal I_{2k-1}),
 \qquad \mathcal C_j=\frac1{j+1}\binom{2j}{j}.
\]
The polynomial $\mathcal R_k$ is independent of momentum. The identity therefore compares root multisets at different highest weights. We find that $S_k$ has shifted weight exactly $2k+2$, answering Question~3.7 of \cite{MR2026}. Polynomial membership, an upper bound of $8k$, the second moment and a finite certificate for a candidate third moment were obtained in \cite{KSL2026}. Appendix~\ref{Sec:Moments} derives the sharp bound from the connected products of transpositions in a character expansion. Appendix~\ref{Sec:Charges} identifies the charges at all spins. At known noninteger momentum the first $2\lfloor\sqrt N\rfloor-1$ positive root moments already recover the level-$N$ excited-state spectral determinant relative to the vacuum (Section~\ref{sec:finite}).

\section{Classification of the rational oscillators}\label{sec:classification}
For $\beta\in\mathbb C$ and monic $F\in\mathbb C[y]$ with $F(0)\ne0$, put
\begin{equation}\label{eq:intrinsicH}
 H_{\beta,F}=-\partial_x^2+x^2+(\beta^2-1/4)x^{-2}-2\partial_x^2\log F(x^2).
\end{equation}
At every pole away from the origin we require that every local solution of $H_{\beta,F}u=Eu$ be meromorphic for every $E\in\mathbb C$. The momentum $\beta$ fixes the centrifugal term. Together with the vacuum this gives the even rational extensions of \cite[Definitions~5.1--5.3]{MR2026}. Indeed, for the polynomial $D(x)$ in the general rational extension, evenness of the potential gives $(\log(D(-x)/D(x)))''=0$. The logarithmic derivative of this rational ratio is constant and tends to zero at infinity. Thus the ratio is constant, and $D(0)\ne0$ fixes it to one. The additional BLZ symmetry $V(x)=-V(ix)$ amounts to $F(y)=P(y^2)$. We call such a monic $P$ with $P(0)\ne0$ an intrinsic BLZ polynomial of degree $\deg P$.

Write $\Phi_{\lambda,\mu}^{(\beta)}(y)$ for the monic polynomial obtained by removing the Gaussian and power of $x$ from a Wronskian of two lists of radial Laguerre eigenfunctions. The lists are indexed by partitions $\lambda,\mu$, with equation~\eqref{blz:laguerre-wronskian} fixing the gauge, ordering and normalization. A representative is reduced when its polynomial is nonzero at the origin. We call a potential canonical if it has a reduced representative of this form, up to an additive energy constant. In particular $F=1$ gives the ordinary radial oscillator.

\begin{theorem}[Classification of even extensions]\label{th:classification}
Fix $\beta\in\mathbb C$. For every even rational extension \eqref{eq:intrinsicH} with the stated local monodromy, there are partitions $\lambda,\mu$ such that $F=\Phi_{\lambda,\mu}^{(\beta)}$ in reduced form. If the normalizing Vandermonde in \eqref{blz:laguerre-wronskian} vanishes at $\beta$, the coefficients of $\Phi_{\lambda,\mu}^{(\beta)}$ are obtained by first making the polynomial monic at generic momentum and then specializing to $\beta$. For the BLZ symmetry one has $\mu=\lambda'$.
\end{theorem}

This is Conjecture~5.14 of \cite{MR2026}. Folding the differential equation into the variable $y=x^2$ connects it to a radial oscillator by rational Darboux transformations. Starting at the oscillator, we identify the seed at each successive step. At integer momentum the two spectral ladders can meet at the energy of that seed.

\subsection{A rational factorization chain}
Let $V$ denote the potential in \eqref{eq:intrinsicH}. The local Duistermaat--Gr\"unbaum criterion \cite{DuistermaatGrunbaum1986,GGMcorr} gives at a nonzero pole $p$ an integer $s\ge1$, a principal term $s(s+1)/(x-p)^2$, and zero coefficients of the odd Laurent powers $-1,1,\ldots,2s-1$. With $t=x-p$, define
\[
 \Lambda_s=\Big\{\sum_{i\ge-s}a_i t^i:\ a_{-s+1}=a_{-s+3}=\cdots=a_{s-1}=0\Big\}.
\]
The singular part of $H$ on $t^i$ gives $[s(s+1)-i(i-1)]t^{i-2}$, with zero coefficient at $i=-s,s+1$. The even regular powers preserve the required parity and the first allowed odd power cannot hit a prohibited index. Thus $H\Lambda_s\subseteq\Lambda_s$.

Let $d(y)=\prod(y-p^2)^{s_p}$ with one representative for each distinct value of $p^2$. Both signs have the same $s_p$. Put $G=x^{\beta+1/2}e^{-x^2/2}/d(x^2)$. Requiring $G f(x^2)\in\Lambda_{s_p}$ at every nonzero pole imposes finitely many homogeneous linear conditions on $f\in\mathbb C[y]$. Call this space $U$. In $y$, the rational operator $T=G^{-1}HG$ has second derivative coefficient $-4y$, first derivative coefficient $4y+O(1)$ at infinity, and is regular on analytic functions at $y=0$ by indicial cancellation. For $f\in U$, $T f$ has no pole at the points $p^2$ by the local invariance just proved, so $Tf\in U$. It preserves the degree filtration and acts on the degree-$k$ leading coefficient by $4(k-\deg d)+2\beta+2$. These eigenvalues are pairwise distinct. Triangularization on the finite degree filtration therefore gives an eigenpolynomial in every degree occurring in $U$, which omits only finitely many degrees. This proves exceptionality (including the classical case).

By \cite[Theorem~6.7]{GGM2019}, $T$ is Darboux connected to a Bochner operator. Theorem~3.10 of the same work realizes this connection by rational gauge equivalence or a finite chain of rational first-order factorizations. All operators have leading coefficient $p=-4y$. For a factor $A=a(y)\partial_y+c(y)$ intertwining consecutive operators, comparison of order two gives $\widehat q=q+p'-2pa'/a$ for their first derivative coefficients. A rational gauge changes $q$ by a rational logarithmic derivative times $2p$. In either case the change is $O(1)$ at infinity. Hence the Bochner endpoint has first derivative coefficient $4y+c_1$ and constant zeroth coefficient. Writing $y=x^2$ and eliminating the first derivative gives the radial oscillator $H_{\beta_0,1}$ up to a constant. The Laguerre gauge is $x^{\beta_0+1/2}e^{-x^2/2}$ with $\beta_0=-1-c_1/4$. Exchanging the two factors at each step traverses the chain from the oscillator.

In the $x$ variable the unnormalized first derivative coefficient at step $i$ is $v_i(x)=[1+q_i(x^2)/2]/x$, an odd rational function. The scalar multiplier $G_i$ that puts the operator into Schr\"odinger form satisfies $G_i'/G_i=-v_i/2$. A first-order factor between normalized Schr\"odinger operators has constant leading coefficient, by intertwining at order two. Its kernel is generated locally by a solution $u$ of the parent eigenvalue equation with
\[
 u'/u=G_i'/G_i-2x\,c(x^2)/a(x^2).
\]
In particular $u'/u$ is odd rational, even when the multipliers themselves are multivalued. The resulting potential is $V-2(\log u)''$. Rational gauge equivalence alone gives the same Schr\"odinger representative: the induced zeroth-order intertwiner is constant. Thus it suffices to prove stability of the canonical family under precisely these first-order steps.

\subsection{Identifying a Darboux seed at a collision}
\begin{lemma}\label{lem:stability}
Suppose the parent $H_{\beta,F}$ is canonical in reduced form. For every eigenfunction $u$ whose logarithmic derivative is odd rational, its Darboux transform is canonical, allowing an additive constant. This holds for every $\beta\in\mathbb C$.
\end{lemma}
\begin{proof}
Subtract the parent's energy constant. At every nonzero finite point, solutions of the parent equation are meromorphic, so poles of $u'/u$ there are simple with integral residues, equal at $p$ and $-p$ by oddness. At zero the Riccati equation permits at most a simple pole with residue $1/2\pm \beta$ (including a possible zero residue). Comparing at infinity fixes the polynomial part of the odd rational function to $\pm x$. Integration gives
\[
 u=x^\rho e^{\sigma x^2/2}R(x^2),\qquad R\in\mathbb C(y),\qquad \sigma=\pm1 .
\]
First take $\sigma=-1$. Continuation through a half-turn multiplies the quasi-rational expression by a scalar, so the same solution decays on both real rays. Nonzero finite poles have trivial monodromy. Its energy is therefore a zero of the Stokes multiplier $T_{\lambda,\mu}(E,\beta)$, which is proportional to the Wronskian of the two subdominant solutions in \cite[(5.12)]{MR2026}. The canonical parent has an explicit Stokes multiplier.

Choose fixed padding lengths $r,s$ for the parent. Here $\delta_r=(r-1,r-2,\ldots,0)$. Write $D_+=\lambda+\delta_r$, $D_-=\mu+\delta_s$ for the nonnegative deleted degrees, $\gamma=\beta-r+s$ and $K=r+s$. At a parameter $\beta'$ varying near $\beta$ take the same lists, with $\gamma'=\beta'-r+s$. The undeleted indices give the two ladders
\begin{equation}\label{eq:ladder}
 E_{\pm,k}(\beta')=4k+2\pm2\gamma'-2K,\qquad k\in\mathbb Z_{\ge0}\setminus D_\pm .
\end{equation}
Choose an integer $M\ge0$ larger than every deleted index in the list under consideration. To locate the zeros at resonance, set $z_\pm=(E+2K-2\mp2\gamma')/4$. The Stokes product of \cite[Theorem~5.12(III), eq.~(5.20)]{MR2026}, valid for all momenta, is, up to a nonzero numerical factor, the product over the two signs of
\begin{equation}\label{eq:entireladder}
 f_D(z)=\frac{1}{\Gamma(-z)\prod_{k\in D}(z-k)}
   =(-1)^M\frac{\prod_{0\le k<M,\ k\notin D}(z-k)}{\Gamma(M-z)},\quad
 M>\max(D\cup\{-1\}).
\end{equation}
Every factor on the right is entire. Its zeros are exactly $\mathbb Z_{\ge0}\setminus D$. A removed label in one ladder cannot cancel a zero contributed by the other. Thus there is at least one sign and one fixed undeleted index $k$ in \eqref{eq:ladder} realizing the prescribed energy at $\beta$. Retain any such label.

Let $F_{\beta'}(y)$ be the monic polynomial of the parent. Append $k$ to the corresponding list and let $F^{\rm new}_{\beta'}(y)$ denote the monic polynomial of the resulting lists with the same oscillator parameter $\gamma'$. The enlarged lists have momentum $\beta'\pm1$. For generic $\beta'$ Crum's formula gives a solution of the parent equation at precisely \eqref{eq:ladder} proportional to
\begin{equation}\label{eq:seedratio}
 U_{\beta'}(x)= e^{-x^2/2}x^{1/2\pm \beta'}
            F^{\rm new}_{\beta'}(x^2)/F_{\beta'}(x^2).
\end{equation}
In the Wronskian ratio, the new seed contributes one Gaussian and changes the prefactor by $x^{1/2\pm\beta'}$. Write $F=F_{\beta'}$, $G=F^{\rm new}_{\beta'}$, $R=G/F$ and $\rho=1/2\pm\beta'$. The equation for \eqref{eq:seedratio}, with primes denoting $y$ derivatives and $E=E_{\pm,k}(\beta')$, is
\[
 -4yR''+(4y-4\rho-2)R'
 +\left(2\rho+1-E-4\frac{F'}F-8y\left(\frac{F'}F\right)'\right)R=0.
\]
Multiplication by $F^3$ gives a polynomial identity in $y$ and $\beta'$, since $F$ and $G$ are monic of fixed degrees with polynomial coefficients in $\beta'$ \cite[Section~2]{MR2026}. We may therefore set $\beta'=\beta$ even when the unnormalized seed Wronskians vanish. On the positive ray the specialized solution is asymptotic to $e^{-x^2/2}x^{1/2\pm\beta+2(\deg G-\deg F)}$. It spans the unique subdominant line there \cite[Lemma~5.6]{MR2026}, so $U_\beta\propto u$. When two undeleted labels meet, both give this same line.

Taking the logarithmic derivative in \eqref{eq:seedratio} yields the identity of potentials
\[
 V_{\beta,F_\beta}-2(\log u)''=2+V_{\beta\pm1,F^{\rm new}_\beta}.
\]
If the new polynomial has a zero at the origin, the reduced-triple equivalence in \cite[Theorem~5.12(I),(IV)]{MR2026} supplies a reduced canonical representative. The normalized rational potential is unchanged. For example a factor $y^d$ adds $4d/x^2$ to its displayed centrifugal term. The continuation of \eqref{eq:seedratio} therefore includes children whose nominal momentum differs from their reduced momentum.

For $\sigma=+1$ apply the rotation $V(x)\mapsto -V(ix)$, $E\mapsto-E$, $u(x)\mapsto u(ix)$. It preserves the oscillator coefficient, maps a canonical parent to a canonical parent by \cite[Theorem~3.1]{MR2026} ($y\mapsto-y$), and turns this seed into a decaying seed. It commutes with the Darboux potential formula since the second derivative changes sign. Rotating the result back proves the assertion also for $\sigma=+1$.
\end{proof}

\begin{proof}[Completion of the proof of Theorem~\ref{th:classification}]
Starting from $H_{\beta_0,1}$, Lemma~\ref{lem:stability} gives a reduced Wronskian representative at each step. At the endpoint the prescribed behaviour at infinity fixes the additive constant to zero. The coefficient at the origin determines the reduced momentum up to sign. Exchanging the two seed lists, if necessary, selects the sign $\beta$. The two monic polynomial factors then agree: the second logarithmic derivative of their ratio vanishes and the ratio is rational with value one at infinity. Under the additional BLZ symmetry, \cite[Theorem~5.12(VI)]{MR2026} gives $\mu=\lambda'$.

\end{proof}

\paragraph{A confluent example.} Two-step confluent extensions of the radial oscillator were constructed in \cite[Section~5]{GrandatiQuesne2015}. In the ground-state case one can identify the confluent primitive directly with the specialization of the ordinary two-list Wronskian. For $D_+=\{0\}$ and $D_-=\{m\}$, $m\ge1$, the two vacuum seeds coalesce at base momentum $\gamma=m$. Writing $L_m=\widehat L_m^{(-\gamma)}$ for the monic Laguerre polynomial, the normalized two-seed factor is $(y L'_m-\gamma L_m)/(m-\gamma)$. The Laguerre derivative and parameter-shift identities give $\widehat L_m^{(-\gamma-1)}$. Its specialization at $\gamma=m$ is $m!\sum_{k=0}^{m}y^k/k!$, in agreement with the rational confluent primitive $\int x^{2m+1}e^{-x^2}\,dx$ after removal of the Gaussian and an overall constant. At $m=1$ the factor is $y+1$.

\section{Spectral coordinates and finite reconstruction}\label{sec:finite}
Write $b=\beta/2$ and $h=h(\beta)=(\beta^2-1)/8$ for the highest weight. Here $\beta$ denotes momentum. The coupling of \cite{BLZ1997} is fixed by $c=-2$.
The Verma module $V_h$ has central charge $c=-2$. Write $V_h[N]$ for its level-$N$ space, $L_h$ for its simple quotient and $\pi:V_h\to L_h$ for the quotient map.
Our charges are the zero modes of the recursively left-associated normal products of the multiplicative-coordinate stress tensor, as in \cite[(7.7)--(7.8)]{MR2026}. Appendix~\ref{Sec:Charges} proves their bilinear form.

For a partition $\lambda$, let $A_\lambda=\{\lambda_i-i+1/2:i\ge1\}$ be its occupied half-integers. The vacuum filling is $A_\varnothing$. Their finite symmetric difference consists of particles at $\alpha_i+1/2$ and holes at $-\ell_i-1/2$, where $(\alpha_i\mid\ell_i)_{i=1}^d$ are the Frobenius coordinates. Write
\[
 M_j=\sum_{a\in\mathbb Z+1/2}(a+b)^j
       (\mathbf1_{A_\lambda}(a)-\mathbf1_{A_\varnothing}(a)),\qquad M_0=0.
\]
Two identities proved in Appendices~\ref{Sec:Moments}--\ref{Sec:Charges} will be used throughout. First, the Schur state has eigenvalue
\begin{equation}\label{eq:spectralinput}
 e_n(\lambda,b)=h^n+\sum_a Q_n(a+b)
 (\mathbf1_{A_\lambda}(a)-\mathbf1_{A_\varnothing}(a)),\qquad
 Q_n(x)=2^{-n}x^n\big((x+1)^n-(x-1)^n\big).
\end{equation}
Thus the first $s$ charges and the first $s$ odd $M_j$ determine one another at fixed $b$. For the monic degree-$N$ specialization $P_\lambda^{(\beta)}(z)$ of the Laguerre Wronskian, write $S_k$ for the sum of the $k$th powers of its roots. Once $\mathcal I_1=h+N$ is fixed, the sequence $S_1,S_2,\ldots$ and the remaining charge eigenvalues $\mathcal I_{2n-1}=e_n$ ($n\ge2$) determine one another by the momentum-independent triangular polynomial map of Theorem~\ref{blz:moment-charge-correspondence}. The polynomial specialization exists even when $P(0)=0$. The BLZ potential at the assigned momentum requires $P(0)\ne0$ \cite[Definition~5.3 and Theorem~5.12]{MR2026}.

\begin{theorem}\label{th:finite}
Let $N\ge1$, $D=\lfloor\sqrt N\rfloor$. If $\beta\notin\mathbb Z$, the first $2D$ charges separate the joint eigencharacters indexed by partitions of $N$, and $S_1,\ldots,S_{2D-1}$ determine the polynomial.
At any complex momentum, the first $D+1$ charges together with their first momentum derivatives along the partition branch distinguish all partition labels. Equivalently, at known level and momentum one can use the first $D$ root moments and their derivatives.
\end{theorem}
\begin{proof}
Put $X=\{b+\alpha_i+1/2,\ell_i+1/2-b:1\le i\le d\}$ as a multiset. Then
\[
 R_\lambda(t)=\prod_{x\in X}\frac{1+xt}{1-xt},\qquad
 \log R_\lambda(t)=2\sum_{r\ge1}M_{2r-1}\frac{t^{2r-1}}{2r-1}.
\]
For two diagrams, agreement of $d_\lambda+d_\mu$ odd moments gives a zero of order at least $2(d_\lambda+d_\mu)+1$ in the cross-multiplied difference, a polynomial of degree at most $2(d_\lambda+d_\mu)$. Hence the rational functions agree. At noninteger momentum the two sets of possible coordinates are disjoint, their members are nonzero and opposite members cannot occur. The poles recover $X$ and distinguish the arm and leg coordinates. Use $d\le D$.

For the second assertion use signed particles and holes before reflection. Set
\[
 H_\lambda(u)=\prod_{i=1}^d
 \frac{u-(b-\ell_i-1/2)}{u-(b+\alpha_i+1/2)},\qquad
 \log H_\lambda(u)=\sum_{j\ge1}\frac{M_j}{j u^j}.
\]
The numerator and denominator have no common point, at any $b$. Differentiation gives $\partial_\beta M_j=(j/2)M_{j-1}$. The data through $r=D+1$ therefore supply every moment through $2D+1$. Matching the expansion through $u^{-2D}$ already forces equality by cross multiplication of two monic rational functions of bidegrees at most $(D,D)$. Poles and zeros give the two Frobenius lists. The triangular transformations can be differentiated since their diagonal coefficients never vanish.
\end{proof}

This rational reconstruction also recovers a spectral observable on the ODE side. With $u=E/4$ and noninteger $\beta$, the zeros of $Q_{+,\lambda}$ lie at $u=b+a$ with $a\notin A_\lambda$, by \cite[(5.23),(5.25)]{MR2026} and $A_{\lambda'}=-(\mathbb Z+1/2\setminus A_\lambda)$. The vacuum ratio, scaled to one at infinity, is exactly $H_\lambda(u)$: the gamma recurrence in (5.23) leaves a rational factor, adding the holes and removing the particles. The corresponding minus determinant follows by conjugation and reversal of momentum. The particle--hole products occur in \cite[(4.28)--(4.34)]{BLZ1997}. The finite bounds above quantify how much local spectral data suffice to reconstruct them. At resonance the derivatives follow individual partition branches as the momentum varies. The number of charges needed to isolate the common eigenline at fixed momentum is determined in Proposition~\ref{prop:finitecharges}.

\section{Eigenvectors at resonant momentum}\label{sec:res}
It suffices to take $\beta=m\in\mathbb Z_{\ge0}$. Changing its sign conjugates the diagram, interchanges the Laguerre seed blocks and leaves $V_h$ unchanged. Put $b=m/2$, $\mathcal L=b+\mathbb Z+1/2$, and $n(x)=\mathbf1_{A_\lambda}(x-b)$. The reference filling is $v_b(x)=\mathbf1_{x<b}$. For $x\in\mathcal L$, $x>0$, record
\[
 s_x=n(x)-n(-x).
\]
Only finitely many entries differ from $-1$. Among pairs with $s_x=0$, let $k$ have occupation $11$ and $j$ have occupation $00$, and put $g=k+j$. If $0\in\mathcal L$, set $c_0=1-n(0)$, and otherwise set $c_0=0$. The nonnegative integer
\begin{equation}\label{eq:defect}
 w=2j+c_0
\end{equation}
is the number of additional particles that can be inserted without changing $s$, including the central site when present. We call a configuration saturated if $w=0$.

\begin{theorem}\label{th:res}
The following statements hold at every integer momentum and every level.
\begin{enumerate}
\item The common spectral characters of the local charges are indexed by $s$. Their algebraic multiplicities on $V_h[N]$ are $\binom{g}{k}$. Each joint generalized eigenspace contains exactly one common eigenline.
\item Let $\mu$ be the partition obtained by filling every empty pair and the vacant central site, and reading the resulting occupation relative to the vacuum at $b_*=b+w$. The unique joint eigenline belongs to this character in the embedded Verma module of highest weight $h_* = ((m+2w)^2-1)/8$. It has nonzero projection into $L_h$ exactly when $w=0$.
\item With $L=h_*-h=w(m+w)/2$,
\begin{equation}\label{eq:factor_full}
 P_\lambda^{(m)}(z)=z^L P_\mu^{(m+2w)}(z),\qquad
 P_\mu^{(m+2w)}(0)\ne0.
\end{equation}
For $w>0$, the multiplicity of the zero in $z$ is the level of the deepest singular submodule containing the common eigenline.
\end{enumerate}
\end{theorem}
Here $P_\lambda$ is the continued monic Wronskian of Appendix~\ref{Sec:Moments}. We first locate the common eigenline and then compute its singular level independently from the two seed lists.

\subsection{Characters and their multiplicities}
At fixed $b$, equality of the odd moments is equivalent to equality of $s$. Indeed the difference is a finite sum of the form $\sum_{x>0}x^{2r-1}\Delta s_x$. The Vandermonde matrix in the distinct $x^2$ is invertible. The point $x=0$ contributes nothing to these moments. Within a fixed charge sector its occupation is determined by parity: changing a pair of zero signature between $00$ and $11$ changes particle number by two. Consequently $k$ is fixed as well. There are exactly $\binom{g}{k}$ states, all of the same level since $M_1=N$.

To transfer this count from Fock space to the Verma module, identify all level-$N$ Verma spaces by their ordered monomials in negative Virasoro modes (the PBW basis). Their charge matrices $A_n(\beta)$ have entries polynomial in $h$. Normal ordering truncates all sums at this level. Off the integers the free-field map is an isomorphism. It follows by polynomial identity that
\[
 \det\!\left(t-\sum_{n=1}^r u_n A_n(\beta)\right)
 =\prod_{|\lambda|=N}\left(t-\sum_{n=1}^r u_n e_n(\lambda,b)\right)
\]
also at resonance, for arbitrary $r$ and independent scalars $u_n$. The commutators vanish identically by the same continuation. A finite set of charges separates the finitely many signatures by the preceding Vandermonde argument. The joint primary decomposition for commuting finite matrices now gives the stated algebraic multiplicities. In particular a saturated signature is simple.

\subsection{A screening constraint on genuine eigenvectors}\label{sec:screen}
Let $U_\beta:V_h\to\mathcal B$ be the free-field map taking the highest vector to the Fock vacuum. It intertwines every Virasoro mode. In the PBW and Schur bases its entries on each level are polynomials in $\beta$, since they are obtained by applying products of the stress-tensor modes to the vacuum. Write $D_n(\beta)$ for the diagonal matrices in \eqref{eq:spectralinput}. Thus
\begin{equation}\label{eq:intertwine}
 D_n(\beta)U_\beta=U_\beta A_n(\beta).
\end{equation}
The kernel of $U_\beta$ is a proper graded submodule and hence lies in the maximal proper submodule.

Use temporarily the full charged wedge, with $\psi_a$ inserting and $\psi_a^*$ removing a particle. The charge-zero stress-tensor modes extend to it by the bilinear formula in the proof of Theorem~\ref{blz:local-diagonalization}:
\[
 T_l=h\delta_{l,0}+\sum_a(a+b):\psi_a\psi_{a-l}^*:_F .
\]
Vacuum constants drop out of commutators. In particular
\[
 [T_l,\psi_u]=(u+l+b)\psi_{u+l},\qquad
 [T_l,\psi_u^*]=-(u+b)\psi^*_{u-l}.
\]
At $\beta=m$ define the pair insertion operator
\begin{equation}\label{eq:screen}
 C_x=\psi_{x-b}\psi_{-x-b},\qquad
 K=\sum_{x\in\mathcal L,\ x>0}x C_x .
\end{equation}
It is finite on every fixed wedge vector. It commutes with every $T_l$: write the sum as half the sum over all $x$, use the commutator above, and shift $x$ to $x-l$ in the term where the first index is shifted. The two coefficients of the same ordered pair are $x(x-l)$ and $x(l-x)$. This cancellation is valid on the algebraic wedge, as only finitely many terms of either commutator can act. Every negative site in each reflected pair is occupied in $v_b$ for $b\ge0$. Hence $K$ kills the vacuum and
\begin{equation}\label{eq:screen_image}
 KU_m=0 .
\end{equation}

Let $v$ be a simultaneous eigenvector in a fixed signature, $y=U_m v$, and denote by $P_s$ projection onto this signature in Fock space. If $y\ne0$, it has signature $s$. Differentiate \eqref{eq:intertwine} with respect to $\beta$ in the fixed PBW basis and evaluate on the fixed vector $v$ at $m$. Projecting to the character removes the two terms containing $U'_m$. One obtains
\[
 P_sD'_n(m)y=P_sU_m A'_n(m)v .
\]
Write $P_s^{(q)}$ for the same signature projector on the charge-$q$ wedge. Pair insertion preserves every $s_x$, so $KP_s^{(0)}=P_s^{(2)}K$. Since $D'_n(m)$ is diagonal in the occupation basis, $D'_n(m)y$ has signature $s$. Applying $K$ to the projected identity and using \eqref{eq:screen_image} gives $KD'_n(m)y=0$ for every $n$.

On the full wedge extend the diagonal operator $D'_n(m)$ by the same occupation sum as on charge zero, with one-particle weight $Q'_n(x)/2$. The scalar vacuum term is immaterial. Its commutator with $K$ on $y$ yields
\begin{equation}\label{eq:vand_screen}
 \sum_{x>0} x Q'_n(x) C_x y=0\qquad(n\ge1).
\end{equation}
Only finitely many pairs can act on $y$. The polynomials $Q'_1,Q'_2,\ldots$ are a triangular basis of even polynomials with nonzero diagonal. Interpolating in $x^2$ in \eqref{eq:vand_screen} gives $C_xy=0$ separately for every $x>0$. At fixed $x$, distinct configurations with that pair empty have distinct images under $C_x$. Thus $y$ has no component with an empty pair. In particular $j>0$ forces $U_m v=0$, and $\pi v=0$.

An odd $m$ has one further constraint. At momentum $-m$ the site $a=m/2$ is empty in the vacuum, and $\psi^*_{m/2}$ commutes with every $T_l$ there. Hence it kills $\operatorname{im}U_{-m}$. Under $\lambda\mapsto\lambda'$ and $m\mapsto-m$, the filling becomes $n'(x)=1-n(-x)$, which preserves the eigenvalues in \eqref{eq:spectralinput}. If the original central site was empty, it is occupied throughout the corresponding opposite-momentum sector. Thus $U_{-m}v=0$. Both free-field maps have the same source Verma module. We have proved
\begin{equation}\label{eq:radical_rule}
 w>0\quad\Longrightarrow\quad
 \text{all common eigenvectors of this character lie in the maximal submodule}.
\end{equation}

\subsection{The singular-vector chain and the eigenline}
We use the Virasoro embedding theorem at $c_{1,2}=-2$, in the form recalled in \cite[Section~2.2.3]{AM2026}. For nonnegative integer $m=2r-s$, take $s=1$ for odd $m$ and $s=2$ for even $m$. Thus $r=(m+s)/2\ge1$. The maximal proper submodule is generated by a singular vector at level $rs$, and is a Verma module with positive momentum
\[
 m_1=m+2s,\qquad h(m_1)-h(m)=rs.
\]
The singular-vector homomorphism from this Verma module is injective: on ordered negative modes it is right multiplication by the nonzero singular-vector polynomial in an enveloping algebra with polynomial associated graded, hence without zero divisors. Iteration gives a nested chain.

The absolute lattice $\mathcal L$ is unchanged along this chain. Increasing $b$ by a positive integer $t$ moves the reference sea by $t$ particles. Put $H_n(u)=((u^2-1/4)/2)^n$. Then $Q_n(x)=H_n(x+1/2)-H_n(x-1/2)$. Consequently
\[
 H_n(b+t)-H_n(b)=\sum_{i=0}^{t-1}Q_n(b+1/2+i).
\]
In \eqref{eq:spectralinput} this is exactly the change of vacuum subtraction. Two configurations, even in different modules of this chain, have the same joint eigenvalues precisely when they have the same $s$: the possible common constant cancels by this telescope, and the converse follows by Vandermonde. The sea shift must also agree with the total particle number.

For a fixed $s$, the maximal possible sea shift is $w$. Filling all $00$ pairs and the central vacancy attains it uniquely. For even $m$ the available shifts are $0,2,\ldots,2j$. For odd $m$ they are every integer from $0$ to $2j+c_0$. For the latter statement one may first fill a vacant center, or, if it is occupied and an empty pair remains, fill that pair and empty the center. These shifts are exactly the successive highest weights along the chain up to $b_*$. At the terminal weight the character is algebraically simple and is absent from its maximal submodule, since a further shift exceeds capacity. A simple joint eigenline therefore survives in that quotient.

For any earlier weight \eqref{eq:radical_rule} puts every genuine common eigenvector into the next Verma submodule. The singular embedding intertwines all charges, so the space of such eigenvectors is exactly its counterpart in that next module. Induction back from the terminal weight proves uniqueness of the line, its depth and the projection assertion in Theorem~\ref{th:res}. Taking $n=1$ in \eqref{eq:spectralinput} shows that the terminal partition has size $N-(h_*-h)$. In particular $h_*-h\le N$.

\subsection{Which Laguerre Wronskians have a nonzero constant term?}
Take equal paddings $R>m$ for $\lambda$ and $\lambda'$, larger than both lengths. Let $U=\{\lambda_i+R-i\}_{i=1}^R$ and $V=\{\lambda_i'+R-i\}_{i=1}^R$. We first compute the order at $\beta=m$ of the constant coefficient $P_\lambda^{(\beta)}(0)$ as a function of momentum. We will then specialize the entire polynomial and find the multiplicity of its zero in $z$.

For generic $\beta$, expansion of the Wronskian at $x=0$ gives, up to a nonzero constant depending only on the two seed lists,
\begin{equation}\label{eq:constantval}
 P_\lambda^{(\beta)}(0)\ \propto \frac{\prod_{i,l=0}^{R-1}(l-i-\beta)}
      {\prod_{u\in U,v\in V}(v-u-\beta)}
 \frac{\prod_{u\in U}(1+\beta)_u\prod_{v\in V}(1-\beta)_v}
 {\prod_{i=0}^{R-1}(1+\beta)_i(1-\beta)_i}.
\end{equation}
Here $(a)_i$ is the rising factorial. To verify the formula, remove the Gaussian common to all seeds. In each block the lowest nonzero alternating term uses the powers $0,1,\ldots,R-1$ of $x^2$. Their mixed Vandermonde gives the numerator of the first ratio, while the leading normalization at infinity gives its denominator. The coefficient array of a monic Laguerre seed of degree $u$ and parameter $a$, divided by its constant term, has entries $(-1)^i u^{\underline i}/(i!(1+a)_i)$. After these row and column factors are removed the determinant is a nonzero ordinary Vandermonde. This proves \eqref{eq:constantval} as an identity of rational functions and therefore gives the correct valuation even where individual factors vanish.

At $m>0$ the cross-Vandermonde in the numerator has order $R-m$, canceled by the order from $(1-\beta)_i$ in the denominator. The remaining order is
\[
 \#\{v\in V:v\ge m,\ v-m\notin U\}.
\]
At $m=0$ the Pochhammer factors are units and the same formula reads $R-|U\cap V|$. Write $a=v-R+1/2\in A_{\lambda'}$. Then $a-m\notin A_\lambda$ and $-a\notin A_\lambda$. The cutoff $v\ge m$ discards only sites for which $a-m$ belongs to the occupied tail. In the shifted lattice the two vacancies are at $a-b$ and $b-a$. Noncentral empty pairs contribute twice, a central vacancy once. Thus
\begin{equation}\label{eq:parameter_order}
 \operatorname{ord}_{\beta=m}P_\lambda^{(\beta)}(0)=w .
\end{equation}
For example, the self-conjugate labels at $m=0$ found in \cite[Lemma~5.16]{MR2026} occupy exactly one site of each reflected pair.

The same count gives the full factor at the origin. For each $v\in V$ with $v\ge m$ and $v-m\notin U$, move $v$ from the minus list to the plus list as $v-m$. There are $w$ moves, with distinct sources and distinct targets. Keep the oscillator parameter $\gamma=m$ fixed. After $t$ moves the list lengths are $R+t$ and $R-t$, so the current momentum is $m+2t$. If $\Phi_t$ denotes the current monic two-list polynomial, the seed-transfer identity \cite[Proposition~4.10, eqs.~(4.28), (4.31)]{MR2026} gives
\[
 \Phi_t(y)=y^{m+2t+1}\Phi_{t+1}(y),\qquad
 \Phi_0(y)=y^{w(m+w)}\Phi_w(y).
\]
To identify $\Phi_w$, read both lists on the absolute lattice. A plus degree $u$ lies at $u-R+1/2+b$, and a minus degree $v$ at $v-R+1/2-b$. These coordinates stay fixed as the list lengths and the two sea levels change together. A move fills the plus vacancy at $x=v-R+1/2-b$ and removes the minus particle there. Initially the minus occupation at $x$ is $1-n(-x)$, by conjugacy. Thus the moves fill exactly the sites with $n(x)=n(-x)=0$, including a vacant center once. This set is reflection invariant, so the final minus filling is again the reflected complement of the plus filling. Relative to the new seas the final lists encode $\mu,\mu'$, where $\mu$ is the saturated partition at momentum $m+2w$. Now $z=y^2$ gives \eqref{eq:factor_full}, and \eqref{eq:parameter_order} gives $P_\mu^{(m+2w)}(0)\ne0$.

The distinction between a lost eigenline and a Jordan block already appears at level one. At $m=1$ the partition $(1)$ has a vacant center and no empty pair. Here $P_{(1)}^{(1)}(z)=z$ and $L_{-1}|0\rangle$ is singular. The common eigenline projects to zero although every charge acts on a one-dimensional space.

\begin{corollary}[The projected-eigenvector count]\label{cor:count}
Let $b_N(\beta)$ be the number of distinct intrinsic BLZ polynomials of degree $N$ at momentum $\beta$. Write $\mathcal E_{n,N}(\beta)$ for the span of the eigenvectors of $I_{2n-1}$ in $V_h[N]$. For every $\beta\in\mathbb C$ and $N\ge0$,
\begin{equation}\label{eq:countall}
 b_N(\beta)=\dim\pi\!\left(\bigcap_{n\ge1}\mathcal E_{n,N}(\beta)\right).
\end{equation}
For $\beta\notin\mathbb Z$ both sides equal the partition number $p(N)$. For $m\in\mathbb Z_{\ge0}$ put $a=\lfloor m/2\rfloor$, and let $x_i=i-1/2$ for even $m$ and $x_i=i$ for odd $m$. Then $b_N(-m)=b_N(m)$ and
\begin{equation}\label{eq:countseries}
 \sum_{N\ge0} b_N(m)q^N
 =q^{-\sum_{i=1}^{a}x_i}[u^a]\prod_{i\ge1}(1+u q^{x_i}+q^{2x_i}).
\end{equation}
\end{corollary}
\begin{proof}
By Theorem~\ref{th:classification}, every polynomial counted by $b_N(\beta)$ is some $P_\lambda^{(\beta)}$ with $|\lambda|=N$ and $P_\lambda^{(\beta)}(0)\ne0$. At $\beta=m$, equation~\eqref{eq:parameter_order} selects exactly the saturated labels. Each is alone in its signature, and different eligible labels give different polynomials by \cite[Theorem~5.12(V)]{MR2026}. On the Verma side, the joint primary projectors preserve each $\mathcal E_{n,N}$. Within one primary space the intersection is the common kernel of the $I_{2n-1}-e_n$. By Theorem~\ref{th:res} this kernel is a line, whose projection is nonzero exactly in the saturated case. The projected lines of distinct characters are independent. This gives \eqref{eq:countall}, the identity of \cite[Conjecture~7.10]{MR2026}. Off the integers all partition labels are admissible and the Verma module has the Schur eigenbasis under its free-field isomorphism.

A saturated filling has $a$ double pairs and an occupied center when one is present. Relative to a single occupied negative site in each pair, the possible energy increments are $0,x_i,2x_i$. Mark a double pair by $u$ and subtract the energy of the vacuum double pairs. Extracting $u^a$ gives \eqref{eq:countseries}. At $m=0$ this reduces to $\prod_{i\ge1}(1+q^{2i-1})$, the generating function for self-conjugate partitions.
\end{proof}

\section{The full algebra on a resonant sector}\label{sec:slice}
The character multiplicity hides more structure than its common eigenline. Fix a signature, let $x_1,\ldots,x_g$ be its positive zero-signature sites, and index the configurations by the $j$-element subset $J$ of pairs that are empty. Particle-number conservation relative to the original vacuum gives $k-j=\lfloor m/2\rfloor+c_0$. Write $\mathcal S=\{J\subset\{1,\ldots,g\}:|J|=j\}$, let $t_i(J)=\mathbf1_{i\in J}$ and filter $\mathbb C^{\mathcal S}$ by the degree in the $t_i$. Denote this filtration by $F_d$ and its associated graded algebra by $B_{g,j}$. Write $X_i$ for the degree-one class of $t_i$ (zero if $j=0$).

The orbit of the zero--one vector with $j$ ones is exactly $\mathcal S$. Thus $B_{g,j}$ is the Garsia--Procesi algebra for the two-row shape $(g-j,j)$, equivalently the complex cohomology ring of its type-A Springer fiber with degrees halved \cite{GP1992,Griffin2022}. To identify the specialized action on the Verma module, we use the unique eigenline of Theorem~\ref{th:res} to prove that the action is faithful.

\begin{theorem}\label{th:slice}
The joint primary space $E_s$ of the Verma module carries the dual regular representation of $B_{g,j}$. In this representation $I_{2n-1}-e_n$ is the transpose of multiplication by
\begin{equation}\label{eq:slice_linear}
 \ell_n=-\sum_{i=1}^g Q'_n(x_i)X_i.
\end{equation}
Every $I_{2n-1}$ with $n\ge2$ has largest Jordan block of size exactly $j+1$ on $E_s$. All its block sizes, including their multiplicities, follow from the rank formula \eqref{eq:rankslice} below. The joint nilpotent algebra has zero products of length $j+1$ and a nonzero product of length $j$ when $j>0$.
\end{theorem}

\begin{proof}
Use $R=\mathbb C[[\epsilon]]$, $\beta=m+\epsilon$, and its fraction field. A fixed generic linear combination of finitely many charges separates the signature from the others at $m$. The isolated primary projector lifts to an analytic projector near $m$ by a contour integral, hence to a matrix over $R$. Its image is free of rank $d_s=\binom gj$. Over the fraction field the partition branches diagonalize it, with exactly the labels $J\in\mathcal S$. Thus the unital $R$-algebra of restricted charge matrices embeds in $R^{\mathcal S}$ by taking diagonal values over the fraction field. Each value vector has the form
\[
 f_n(\epsilon)\mathbf1-\sum_i t_i
 \left(Q_n(x_i+\epsilon/2)+Q_n(-x_i+\epsilon/2)\right)
\]
for a scalar $f_n$ common to the signature. Full pairs contribute both terms, and an empty pair removes them. The parenthesis is $\epsilon Q'_n(x_i)+O(\epsilon^3)$. The matrix $(Q'_n(x_i))_{1\le n,i\le g}$ is invertible by the even-polynomial Vandermonde. Dividing the parentheses by $\epsilon$ gives an invertible matrix over $R$. Consequently the image algebra is exactly $\mathcal A=R[\epsilon t_1,\ldots,\epsilon t_g]$. For $g=0$ it is simply $R$.

The residue algebra $\mathcal A/\epsilon\mathcal A$ is canonically $B_{g,j}$: an element with leading power $\epsilon^a$ at that degree contributes its coefficient modulo $F_{a-1}$ in $F_a$. More formally, take a basis of $\mathbb C^{\mathcal S}$ adapted to $F_0\subset F_1\subset\cdots$ and multiply each new basis vector in degree $a$ by $\epsilon^a$. These vectors form an $R$-basis of $\mathcal A$, and their reduced products are exactly those of the associated graded. In particular its dimension is $d_s$. Reduction of charge matrices surjects from this algebra to the actual unital matrix algebra $A$ on $E_s$. To see that no dimension is lost, let $\mathfrak m$ be the maximal ideal in this local matrix algebra. By Theorem~\ref{th:res}, $\dim (E_s^*/\mathfrak m E_s^*)=\dim\operatorname{ann}_{E_s}(\mathfrak m)=1$. Nakayama's lemma gives a cyclic vector for $E_s^*$. Its orbit has dimension $d_s$, so $\dim A\ge d_s$. Both surjections, from the residue algebra to $A$ and from $A$ to the cyclic module, are therefore isomorphisms. The specialization of the displayed value vector gives \eqref{eq:slice_linear}, since positive-order scalar terms vanish in the residue algebra.

Square-free products of $j$ indicators are the point delta functions, so $F_j=\mathbb C^{\mathcal S}$. All positive-degree products of length $j+1$ vanish in the graded algebra. To prove sharpness for one charge, write $c_i=-Q'_n(x_i)$. For $n\ge2$ these numbers are distinct since $Q'_n$ is strictly increasing on $x>0$. Since $k-j=\lfloor m/2\rfloor+c_0\ge0$, there are at least $2j$ sites. Choose $2j$ of them and split them into disjoint pairs $(u_a,v_a)$. Evaluate functions on the $2^j$ configurations choosing one element from each pair, and take their alternating sum. This functional kills $F_{j-1}$, since every monomial of lower degree omits a pair. Applied to $(\sum_i c_i t_i)^j$, it gives, up to sign, $j!\prod_a(c_{u_a}-c_{v_a})\ne0$. Hence $\ell_n^j\ne0$. Transposition preserves Jordan type.
\end{proof}

For the signed momentum convention, let $n_{00}$ and $n_{11}$ count the empty and full reflected pairs before taking the nonnegative representative. Reversal of momentum and conjugation exchange the two counts. The sector formula for either sign is therefore $1+\min(n_{00},n_{11})$. At level one the partition $(1)$ has one empty pair at $\beta=-2$ and one full pair at $\beta=2$. Both fillings give a block of size one.

\subsection{Jordan block sizes}
\begin{corollary}\label{cor:globaljordan}
For every $n\ge2$, the largest Jordan block of $I_{2n-1}$ on the entire level $N$ of $V_{h(m)}$, at any integer momentum $m$, has size
\[
 1+\left\lfloor\frac{\sqrt{m^2+8N}-|m|}{4}\right\rfloor .
\]
\end{corollary}
\begin{proof}
Take $m\ge0$, $a=\lfloor m/2\rfloor$. In increasing order the positive sites are $x_i=i-1/2$ for even $m$ and $x_i=i$ for odd $m$. Relative to negative single occupancy a zero-signature pair costs $x_i$ and a reversed single occupancy costs $2x_i$, irrespective of which zero pairs are empty. The vacuum has energy offset $\sum_{i=1}^a x_i$. There are $g=a+2j+c_0$ zero pairs. Thus the smallest possible level with $j$ empty pairs is attained with $c_0=0$ and the first $a+2j$ pairs of zero signature:
\[
 N_{\min}(j)=\sum_{i=a+1}^{a+2j}x_i=j(m+2j).
\]
For $j\ge1$ every larger level is attained by moving the last zero-signature pair the required number of sites outward and moving the displaced negative single occupancy inward. Solving $j(m+2j)\le N$ and applying Theorem~\ref{th:slice} proves the formula. If the floor is zero, all sectors are one-dimensional.
\end{proof}
At $m=0$ the first blocks of size three occur at level eight. At every fixed integer momentum the block sizes grow without bound as $N$ increases.

\paragraph{Common endpoint of the longest chains.}
Let $\mathcal L_s$ be the common eigenline in $E_s$ and put $N_n=(I_{2n-1}-e_n\mathbf1)|_{E_s}$. For $j>0$ and every $n\ge2$,
\[
                  \operatorname{im}N_n^{\,j}=\mathcal L_s .
\]
Indeed, $N_n^j\ne0$ by Theorem~\ref{th:slice}, and every centered charge annihilates its image because every product of $j+1$ centered charges vanishes. Theorem~\ref{th:res} identifies their common kernel with $\mathcal L_s$. In particular, each higher charge has a single block of size $j+1$ on this sector. Its final eigenvector spans the same line for every charge.

Under the higher KdV evolution $e^{-tI_{2n-1}}$, a vector $v\in E_s$ with $N_n^jv\ne0$ has a term $e^{-te_n}(-t)^j N_n^jv/j!$. A linear functional nonzero on $\mathcal L_s$ detects this coefficient. The projection to the irreducible quotient kills it, and the ordinary trace on $E_s$ is simply $\binom gj e^{-te_n}$. Ordinary cylinder time is generated by $I_1$.

For an explicit rank algorithm let $V_a$ be the matrix with rows $J\in\mathcal S$ and columns the subsets $T$ of size at most $a$, with entries $\mathbf1_{T\subseteq J}$. Its columns span $F_a$. Use a matrix with no columns for $V_{-1}$. Put $D=\operatorname{diag}_J(\sum_{i\in J}c_i)$. The rank of the $r$th power on the graded algebra is
\begin{equation}\label{eq:rankslice}
 R_r=\sum_{a=0}^{j-r}\left(\operatorname{rank}[V_{a+r-1}\mid D^r V_a]-\operatorname{rank}V_{a+r-1}\right)
 \quad(0\le r\le j).
\end{equation}
Indeed each summand is the image dimension from grade $a$ to grade $a+r$, computed modulo the previous filtration step. Set $R_{j+1}=R_{j+2}=0$. The number of blocks of size $r\ge1$ is $R_{r-1}-2R_r+R_{r+1}$ for $r\le j+1$. In particular $j=1$ gives type $(2,1^{g-2})$ for every spin above one, even at arbitrarily large binomial multiplicity. At $m=0$, the first $j=2$ sector has $x_i=1/2,3/2,5/2,7/2$. Section~\ref{sec:jordan} reconstructs its six-dimensional representation explicitly.

There is also an explicit answer for the spectrum formed directly in the irreducible quotient. The free-field map has kernel contained in the maximal submodule. Each level of $L_h$ is therefore a quotient of $\operatorname{im}U_m$, on which the charges act simultaneously diagonally. Let $d_0$ be the signature multiplicity in $V_h$, and $d_1$ its multiplicity in the immediately embedded Verma module (zero if absent). The charges act diagonally with multiplicity $d_0-d_1$ on this character of $L_h$. This dimension may exceed the dimension of the image of genuine Verma eigenvectors. At $m=2$, level four, the triple character has two independent quotient eigenvectors, neither of which lifts to a genuine Verma eigenvector. In its three-dimensional Verma space each higher charge has Jordan type $(2,1)$.

\subsection{How many charges isolate the eigenline?}
On a fixed sector every charge has just one eigenvalue. Finding the common eigenline amounts to taking kernels of the centered charges. The degree-one part of $B_{g,j}$ determines exactly how many are needed.

\begin{proposition}\label{prop:finitecharges}
On a sector with $j>0$, the first $g-1$ higher charges $I_3,I_5,\ldots,I_{2g-1}$ generate the unital charge algebra and isolate its common eigenline. Both tasks require at least $g-1$ elements, even if arbitrary elements of the charge algebra are allowed. On a sector with $j=0$ the algebra consists of scalars.
\end{proposition}
\begin{proof}
Write $B=B_{g,j}$ and let $\mathfrak m$ be its ideal of positive degrees. Since $B$ is generated in degree one, $\mathfrak m/\mathfrak m^2=B_1$. For $0<j<g$, a function $\sum_i a_i t_i$ is constant on the $j$-subsets only if all $a_i$ agree: exchange one site in a subset with one outside it. Hence the sole linear relation among the $X_i$ is $\sum_i X_i=0$, and $\dim B_1=g-1$. The polynomials $Q'_n(x)$, $1\le n\le g$, have successive degrees $0,\ldots,g-1$ in $x^2$, with $Q'_1=1$. Evaluating them at the distinct $x_i^2$ and passing modulo constants shows that $\ell_2,\ldots,\ell_g$ form a basis of $B_1$. They generate $B$. Conversely, the centered parts of any algebra generators must span $\mathfrak m/\mathfrak m^2$.

For centered elements $v_1,\ldots,v_r\in\mathfrak m$, the common kernel of their dual multiplication operators is $(B/(v_1,\ldots,v_r))^*$. Indeed, a functional in this kernel vanishes on each ideal $v_i B$. The kernel is one-dimensional precisely when the $v_i$ generate $\mathfrak m$, which gives the same lower bound. For $j=0$ the sector itself is a line.
\end{proof}

At fixed integer momentum there are sectors with arbitrarily large $g$, by Corollary~\ref{cor:globaljordan} and $g\ge2j$. Projection to the simple quotient can remove part of a common kernel. At the first singular level one can compute exactly how much remains.

\begin{corollary}\label{cor:cutoff}
Let $m=2a\ge0$, $N=m+2$ and $g=a+2$. For the first $r\ge1$ higher charges, with $\mathcal E_{n,N}$ as in Corollary~\ref{cor:count},
\begin{equation}\label{eq:cutoff}
 \dim\pi\!\left(\bigcap_{n=2}^{r+1}\mathcal E_{n,N}(m)\right)
 = p(N)-g+\max\{g-1-r,0\}.
\end{equation}
The projected count $b_N(m)=p(N)-g$ is first attained at $r=a+1$. Even an arbitrary choice of fewer than $a+1$ local charges gives a larger projected dimension on this level.
\end{corollary}
\begin{proof}
Here $N=N_{\min}(1)$. The minimum in the proof of Corollary~\ref{cor:globaljordan} forces the first $g=a+2$ reflected pairs to have zero signature and every other pair to have its vacuum single occupancy. This is the only unsaturated signature. It has $j=1$ and multiplicity $g$. The other $p(N)-g$ labels are simple and saturated. The maximal proper submodule first appears at this level, where it is precisely the common eigenline in the $g$-dimensional sector.

In $B_{g,1}=\mathbb C\oplus\mathfrak m$ one has $\mathfrak m^2=0$ and $\dim\mathfrak m=g-1$. Each independent centered charge therefore imposes one linear condition on $B_{g,1}^*$. By Proposition~\ref{prop:finitecharges} the first $r$ impose $\min(r,g-1)$ such conditions. The common kernel contains the singular line, so its projection has dimension $\max\{g-1-r,0\}$. The simple sectors supply the other $p(N)-g$ dimensions. Any $r$ centered charges impose at most $r$ conditions on this sector, which also proves the lower bound for arbitrary choices.
\end{proof}

\subsection{Recovering the charge matrices from ODE data}
At the resonant value itself all polynomials in a signature are identical. Their nearby coefficients retain the entire charge algebra. For $J\in\mathcal S$ write $P_J(z;\epsilon)=P_{\lambda(J)}^{(m+\epsilon)}(z)$. In the notation of Theorem~\ref{th:slice} define
\begin{equation}\label{eq:jetpol}
 \boldsymbol P_s(z)=\sum_{a=0}^j
 \left[\frac{1}{a!}\left.\partial_\epsilon^a P_J(z;\epsilon)\right|_{\epsilon=0}\right]_{F_a/F_{a-1}}
 \ \in B_{g,j}[z].
\end{equation}
Here differentiation means the Taylor coefficient at zero of the full partition branch. The bracket is applied to each polynomial coefficient as a function of $J$.
\begin{corollary}\label{cor:odejets}
Each Taylor coefficient in \eqref{eq:jetpol} lies in the indicated filtration step. The coefficients of $\boldsymbol P_s$ generate $B_{g,j}$ as a unital algebra. Transposed multiplication by these coefficients, followed by Newton's identities and the triangular root--charge map at fixed $I_1$, recovers all the Verma charge matrices on $E_s$ up to simultaneous similarity.
\end{corollary}
\begin{proof}
Over $R$, the $N$ nonleading coefficients of the monic $P_J$ and its positive power sums generate the same algebra by Newton's identities. In degree $N$, all subsequent power sums are polynomials in these $N$ coefficients. At known level $I_1=h+N$ is scalar, and Theorem~\ref{blz:moment-charge-correspondence} identifies this algebra with $\mathcal A$, in both directions. Thus the order-$a$ coefficient of each branch function belongs to $F_a$. Reduction modulo $\epsilon\mathcal A$ takes it to its associated-graded class and discards all $a>j$, since $F_j$ already consists of all functions. This proves the formula and the generation claim. The dual action follows from Theorem~\ref{th:slice}.
\end{proof}
\begin{corollary}[Reconstruction from first momentum derivatives]\label{cor:firstslopes}
Fix a level and a resonant character. For each colliding branch suppose the nonleading coefficients of $P_\lambda^{(\beta)}$ and their first momentum derivatives are known at the collision. The coefficients and their derivatives are matched by branch, up to one simultaneous permutation of the labels. These data determine the restrictions of all charges to the joint primary space up to simultaneous similarity.
\end{corollary}
\begin{proof}
Regard the coefficients $C_1,\dots,C_N$ as functions on the finite set of branches $\mathcal S$. Their values at the collision are constant on $\mathcal S$. Newton's identities and Theorem~\ref{blz:moment-charge-correspondence} express the $e_n$ in terms of the $C_i$ and the known scalar $I_1=h+N$, and conversely express the $C_i$ in terms of the charges. On differentiation the Jacobian in either direction is common to all branches. Since $I_1'$ is scalar, we obtain the same space of functions in both coordinates:
\[
 W=\operatorname{span}\{1,C_1',\ldots,C_N'\}
   =\operatorname{span}\{1,e_n':n\ge1\}.
\]
The occupation formula in the proof of Theorem~\ref{th:slice} gives $e_n'=\mathrm{const}-\sum_i Q_n'(x_i)t_i$. The Vandermonde matrix in the distinct $x_i^2$ therefore identifies $W$ with $F_1=\operatorname{span}\{1,t_1,\ldots,t_g\}$. Taking pointwise products on the same set of branches now recovers the full filtration:
\[
 F_0=\mathbb C\mathbf 1,\qquad
 F_d=\operatorname{span}\{w_1\cdots w_d:w_i\in W\}\quad(d\ge1).
\]
In the resulting associated graded ring the image of $e_n'$ in $F_1/F_0$ is exactly $\ell_n$. Theorem~\ref{th:slice} identifies the charge on the dual of this ring with $e_n\mathbf 1$ plus transposed multiplication by $\ell_n$. A simultaneous permutation of branches induces an isomorphism throughout. For a negative integer momentum, conjugation of partitions reverses the parameter. The resulting sign on first derivatives is absorbed by the graded automorphism acting as $(-1)^d$ on degree $d$.
\end{proof}

Equation~\eqref{eq:jetpol} uses Taylor coefficients through order $j$ to lift the polynomial. With first derivatives alone, the matching of slopes across coefficients is essential. It allows products to be taken on each branch and so determines the graded algebra. The unique common eigenline makes $E_s^*$ cyclic. Since the algebra and $E_s^*$ both have dimension $\binom gj$, the action on a cyclic vector identifies $E_s^*$ with the regular module. This last step fixes the simultaneous similarity class of the charges.

For example, on the extremal two-state sector of Theorem~\ref{th:extreme}, take $J_0=I_3-e_2\mathbf1$ so $J_0^2=0$ and $J_0\ne0$. On this sector the matrix polynomial is
\[
 P_{(N)}^{(0)}(z)\mathbf1+
 \frac{\left.\partial_\beta P_{(N)}^{(\beta)}(z)\right|_{\beta=0}}
 {3N(N-1)/2}\,J_0 .
\]
For the conjugate branch both slopes change sign. The coefficient of $z^{N-1}$ has nilpotent part $-2J_0$, as required by $S_1=2I_3-2I_1^2$. In this example the two slopes determine the coefficient of $J_0$ directly.

\section{Examples of resonant sectors}\label{sec:jordan}
\subsection{The extremal eigenvalue at zero momentum}
At $m=0$ the algebraic degeneracy associated with the one-row and one-column diagrams gives a full Jordan block for each individual higher charge.
\begin{theorem}\label{th:extreme}
For every $N\ge2$ and every $n\ge2$ the largest eigenvalue of $I_{2n-1}$ on $V_{-1/8}[N]$ is
\[
 (-1/8)^n+Q_n(N-1/2)+Q_n(1/2).
\]
Its generalized eigenspace consists of a single block of size two. These blocks have the same generalized eigenspace and the same eigenline. The line is in the level-two singular submodule of highest weight $15/8$. Writing $P_\varnothing=1$, one has
\[
 P_{(N)}^{(0)}=P_{(1^N)}^{(0)}=z^2 P_{(N-2)}^{(4)},\qquad P_{(N-2)}^{(4)}(0)\ne0 .
\]
\end{theorem}
\begin{proof}
At $b=0$ the positive arm and leg coordinates sum to $N$, and each is at least $1/2$. Their vector, padded by zeros, is majorized by $(N-1/2,1/2,0,\ldots)$. The polynomial $Q_n$ is strictly convex on the positive axis and vanishes at zero. Indeed, its nonzero coefficients at odd powers are positive. Equality in the convexity bound requires the extremal list itself. Its only diagrams are $(N)$ and $(1^N)$. Their slopes in $\beta$ are
\[
 \pm\tfrac12\big(Q'_n(N-1/2)-Q'_n(1/2)\big)\ne0.
\]
The PBW matrix is polynomial in $h=-1/8+\beta^2/8$. The isolated algebraic double eigenvalue admits an analytic rank-two spectral projection in $h$ by a small-circle resolvent integral. If semisimple, its restricted matrix in an analytic frame would be a scalar at $h=-1/8$, and both eigenvalue shifts would be $O(|h+1/8|)$ by a matrix norm bound. The nonzero slopes give shifts of order $|h+1/8|^{1/2}$. This proves the block assertion. The two generic branches correspond to the same pair of partitions for each charge, so their summed projectors agree for generic nearby $h$ and hence at the collision. One pair at $x=1/2$ or $x=N-1/2$ is empty and the other is full. Saturation gives $w=2$, momentum four, and the row of length $N-2$ relative to its new vacuum. Theorem~\ref{th:res} now gives the eigenline and polynomial assertions.
\end{proof}

\subsection{Projection at integer momentum}
At $m=2$ and level four, direct expansion of the Laguerre Wronskians gives
\[
\begin{array}{l@{\qquad}l@{\qquad}r}
\toprule \lambda&P_\lambda^{(2)}(z)& S_1\\\midrule
(4)&z^4-144z^3+3888z^2-17280z+5184&144\\
(3,1)&z^4-48z^3+112z^2+896z-448&48\\
(2,2),\ (2,1,1),\ (1^4)&z^4&0\\\bottomrule
\end{array}
\]
The three branches with $P=z^4$ share a single eigenline. Here $w=2$ and $L=4$. The constant term vanishes to second order in $\beta-2$, while $z=0$ has multiplicity four at $\beta=2$. The eigenline is the highest line of the level-four submodule at momentum six. It disappears on projection, leaving two quotient eigenvectors of this character. The other two characters each have an eigenline that survives. The middle polynomial and the three labels giving $z^4$ differ from the entries in \cite[v3, (7.46)]{MR2026}. Both counts give two surviving lines. The first root moment distinguishes the assignments directly. Here $I_1=35/8$, and \eqref{eq:spectralinput} gives $S_1=2I_3-2I_1^2=2M_3-38$. The values $M_3=43$ for $(3,1)$ and $M_3=19$ for $(2,2)$ give $S_1=48$ and $0$, respectively. The three values in the table also reproduce the spectrum of the PBW matrix in \cite[(7.45)]{MR2026}.

At the same momentum and level $N=6$ the example can be checked without assigning partition labels. The PBW basis has eleven elements. Forming the spans of the ordinary eigenvectors of $I_3,I_5,I_7,I_9,I_{11}$ separately and intersecting them gives a seven-dimensional space. The Shapovalov form maps this intersection to a space of dimension five, in agreement with the coefficient of $q^6$ in \eqref{eq:countseries}. This calculation uses only the Virasoro commutators and the mode recursion.

At odd momentum the central site also enters the count. For $m=1$, $N=6$, the partitions $(3,3)$, $(3,2,1)$ and $(2,2,1,1)$ have zero signature at $x=1,2,3$. One of these pairs is empty, and the central site is vacant. Thus $j=1$ and $w=3$. Saturation gives the vacuum at momentum seven, so all three polynomials equal $z^6$. Each higher charge has Jordan type $(2,1)$, and its length-two chain ends on the singular line at level six. In this example the entire three-dimensional sector projects to zero. Indeed, the immediately embedded Verma module, at momentum three, already contains the same three configurations with their central site filled.

\subsection{The first singular level at momentum ten}\label{sec:leveltwelve}
At $m=10$ the first singular vector appears at level $N=12$. The level has dimension $77$ in the Verma module and $76$ in the simple quotient. The unique unsaturated sector has dimension seven. Table~\ref{tab:cutoff} follows its ordinary eigenvectors as successive higher charges are imposed. The five charges that gave the full projected count at $m=2$, $N=6$ leave one extra projected direction here. Adding $I_{13}$ removes it.

\begin{table}[htbp]
\centering
\begin{tabular}{@{}lrrr@{}}
\toprule
Last charge & Sector kernel & Projected sector kernel & Projected full level\\
\midrule
$I_3$    & 6 & 5 & 75\\
$I_5$    & 5 & 4 & 74\\
$I_7$    & 4 & 3 & 73\\
$I_9$    & 3 & 2 & 72\\
$I_{11}$ & 2 & 1 & 71\\
$I_{13}$ & 1 & 0 & 70\\
\bottomrule
\end{tabular}
\caption{Dimensions at $m=10$, $N=12$. Each row includes all higher charges from $I_3$ through the indicated charge. The last column is the dimension of the image after taking the intersection on the full Verma level.}\label{tab:cutoff}
\end{table}

\begin{samepage}
Every entry can also be obtained from Virasoro matrices in the PBW basis. Put $A_n=8^n I_{2n-1}-195^n\mathbf1$. The scalar subtraction comes from the singular highest weight $h(10)+12=195/8$. The space $\ker A_2^2=\ker A_2^3$ has dimension seven. On it, stacking the matrices $A_2,\ldots,A_{r+1}$ gives the kernels in the table. Their images under the Shapovalov matrix give the projected dimensions.
\end{samepage}

For an independent count of the remaining lines, take $D=A_2+A_3$. Its square vanishes on the seven-dimensional space. Put $q(t)=t^{-7}\det(t\mathbf1-D)$. Reducing modulo $1\,000\,003$ gives $q(0)=463\,450$ and $\gcd(q,q')=1$. The degree-$70$ factor therefore has distinct nonzero roots over $\mathbb C$. Its eigenlines are common to all the charges since they commute with $D$. The Shapovalov matrix has rank $76$ modulo the same prime, and its rational kernel contains the singular line. Thus that line is its entire radical, and all $70$ simple lines survive. This reproduces \eqref{eq:cutoff} without assigning partition labels to the basis vectors.

\subsection{First derivatives in a six-dimensional sector}
At $m=0$, $N=8$, the first sector with a block of size three has six branches. Here one can carry out Corollary~\ref{cor:firstslopes} with just the first three coefficients of $P=z^8+C_1z^7+C_2z^6+C_3z^5+\cdots$. Three of the six slope vectors are
\[
\begin{array}{c@{\qquad}rrr}
 \toprule
 \lambda&C_1'/12&C_2'/120&C_3'/3360\\
 \midrule
 (4,4)&-4&3&2\\
 (4,3,1)&-2&-2&-5\\
 (4,2,2)&-1&-8&2\\
 \bottomrule
\end{array}
\]
The other three partitions are their conjugates and have the opposite slopes. Thus on the set of six branches the constant function and the three slope columns span a space of dimension four. Adjoining pairwise products of its elements raises the dimension to six. This gives graded dimensions $(1,3,2)$ directly from the ODE. For each of $I_3,I_5,I_7$, the successive powers of its nilpotent part have ranks $6,3,1,0$, giving Jordan type $(3,2,1)$.

Order the PBW monomials $L_{-\lambda_1}\cdots L_{-\lambda_r}|h\rangle$ by decreasing lexicographic order of $\lambda$. On $E_s=\ker\bigl[(I_3-(63/8)^2\mathbf1)^3\bigr]$, the last six coefficient functionals form a dual basis $f_1,\ldots,f_6$. Its last element $v=f_6$ extracts the coefficient of $L_{-1}^8|h\rangle$.

For $x_i=i-\tfrac12$, define four operators $Y_i$ on $E_s^*$ by
\[
 \sum_{i=1}^4Y_i=0,\qquad
 -\sum_{i=1}^4 Q_n'(x_i)Y_i=N_n^t\qquad (n=2,3,4),
\]
where $N_n$ is the restriction of $I_{2n-1}-(63/8)^n\mathbf1$ to $E_s$. The coefficient matrix is invertible. The mode recursion \eqref{blz:local-charges} gives $Y_i^2=0$ for all four $i$ and
\[
 \det_{(f_1,\ldots,f_6)}
 [\,v,\;Y_1v,\;Y_2v,\;Y_3v,\;Y_1Y_2v,\;Y_1Y_3v\,]
 =-\frac{1}{1\,053\,000}.
\]
In $B_{4,2}$ the relations $\sum_i X_i=0$ and $X_i^2=0$ reduce the mixed quadratics to two independent classes and force $X_1X_2X_3=0$. They present the algebra, since its graded dimensions are $(1,3,2)$. Under $p\mapsto p(Y)v$, the basis $1,X_1,X_2,X_3,X_1X_2,X_1X_3$ maps to the six columns above. The nonzero determinant thus gives a single intertwiner for the three dual PBW charges and multiplication by $\ell_2,\ell_3,\ell_4$.

\section{Conclusions}
At the free-fermion point the common BLZ polynomial at a collision and the slopes of its branches carry different spectral information. The slopes, taken on the same branches, generate a graded algebra whose dual carries all the local charges. This determines their joint action up to simultaneous similarity at every level.

On a sector with $j>0$ empty reflected pairs at nonnegative momentum, each higher charge has a longest chain of length $j+1$. All these chains end on the same Verma eigenline. The multiplicity of the zero at $z=0$ gives the level of the deepest singular submodule containing that line. A nonzero constant term identifies a line that survives projection. The classification of even rational extensions in \eqref{eq:intrinsicH} makes this a count of all intrinsic BLZ polynomials. At the first singular level for even $m$, exactly $|m|/2+1$ successive higher charges recover the count.

\clearpage
\appendix

\section{Root moments and the sharp weight bound}\label{Sec:Moments}
We first compute the moments of the two-partition Laguerre family. Conjugate partitions then give the BLZ moments. For a partition $\lambda$, set
\begin{equation}\label{blz:shifted-generators}
\begin{split}
p_j(\lambda)=\sum_{i\geq1}\Bigl[&\left(\lambda_i-i+\frac12\right)^{j-1}\\
&-\left(-i+\frac12\right)^{j-1}\Bigr],\qquad j\geq2.
\end{split}
\end{equation}
The sum is finite, $p_2(\lambda)=|\lambda|$, and the algebra of shifted symmetric functions is $\Lambda^*=\mathbb Q[p_2,p_3,\ldots]$ \cite{KO1994,OO1997,IO2002}. Throughout this paper the filtration is
\begin{equation}\label{blz:weights}
\operatorname{wt}p_j=j,\qquad \operatorname{wt}\beta=1.
\end{equation}
The ordinary polynomial degree of $p_j$ in the shifted row coordinates is $j-1$. We write $\operatorname{gr}_d$ for the homogeneous component of weight $d$.

Choose $r\geq\ell(\lambda)$ and $s\geq\ell(\mu)$, pad both partitions with zeros, and put $m_i=\lambda_i+r-i$, $n_i=\mu_i+s-i$ and $a=\beta-r+s$. With monic Laguerre polynomials $\widehat L_n^{(a)}(y)=(-1)^nn!L_n^{(a)}(y)$, define
\[
\psi_\pm^{(a)}(n,x)=e^{-x^2/2}x^{1/2\pm a}\widehat L_n^{(\pm a)}(x^2).
\]
Write $\Psi_+=(\psi_+^{(a)}(m_1),\ldots,\psi_+^{(a)}(m_r))$ and $\Psi_-=(\psi_-^{(a)}(n_1),\ldots,\psi_-^{(a)}(n_s))$ for the ordered seed lists. The monic polynomial $\Phi_{\lambda,\mu}^{(\beta)}$ is fixed by
\begin{equation}\label{blz:laguerre-wronskian}
\begin{split}
&\operatorname{Wr}_x(\Psi_+,\Psi_-)=\Delta(2m+a,2n-a)e^{-(r+s)x^2/2}\\
&\hspace{30mm}\times x^{(r-s)^2/2+a(r-s)}\Phi_{\lambda,\mu}^{(\beta)}(x^2),
\end{split}
\end{equation}
where $\Delta(d)=\prod_{i<j}(d_j-d_i)$. The monic factor has degree $|\lambda|+|\mu|$ and is independent of the padding. When the Vandermonde vanishes, \eqref{blz:laguerre-wronskian} is understood by polynomial continuation. In particular, the coefficient at depth $j$ below the leading term is a polynomial in $\beta$ of degree at most $j$ \cite[Theorems 2.2 and 2.5]{MR2026}. If $y_\alpha$ are its zeros, counted with multiplicity, we define
\begin{equation}\label{blz:root-moments}
\Xi_m(\lambda,\mu;\beta)=\sum_\alpha y_\alpha^m,\qquad m\geq1.
\end{equation}
Newton's identities give $\deg_\beta\Xi_m\leq m$. Two-partition Wronskians also underlie the exceptional Laguerre systems studied in \cite{BonneuxKuijlaars2018}.

The BLZ family is obtained by taking $\mu=\lambda'$. In this case $\Phi_{\lambda,\lambda'}^{(\beta)}$ is even \cite[Theorem 3.1]{MR2026}, and we write
\begin{equation}\label{blz:specialization}
\begin{split}
\Phi_{\lambda,\lambda'}^{(\beta)}(y)&=P_\lambda^{(\beta)}(y^2),\\
S_k(\lambda;\beta)&=\sum_{\alpha=1}^{|\lambda|}z_\alpha^k=\frac12\Xi_{2k}(\lambda,\lambda';\beta),
\end{split}
\end{equation}
where $z_\alpha$ are the zeros of $P_\lambda^{(\beta)}$. The conjugation rule is $p_j(\lambda')=(-1)^jp_j(\lambda)$. Reference~\cite{KSL2026} establishes membership in the shifted symmetric algebra and an all-order upper bound. The sharp weight proposed in \cite[Question~3.7]{MR2026} follows from the character expansion of a Hermite Wronskian and a specialization to one-row partitions.

\begin{theorem}\label{blz:sharp-bound}
For every $m\geq1$, $\Xi_m$ belongs to $(\Lambda^*\otimes\Lambda^*)[\beta]$ and has weight exactly $m+2$. The part of its highest component that is linear in the shifted generators is
\begin{equation}\label{blz:linear-leading}
\begin{gathered}
\begin{aligned}
\operatorname{Lin}_{m+2}\Xi_m&=\sum_{a=0}^mc_{m,a}\beta^{m-a}\\
&\quad\times\bigl[p_{a+2}(\lambda)+(-1)^{m-a}p_{a+2}(\mu)\bigr],
\end{aligned}\\
c_{m,a}=\frac1m\binom{m+a}{a+1}\binom ma.
\end{gathered}
\end{equation}
Consequently, $S_k\in\Lambda^*[\beta]$ has weight exactly $2k+2$, and
\[
\operatorname{Lin}_{2k+2}S_k=\sum_{a=0}^{2k}c_{2k,a}\beta^{2k-a}p_{a+2}.
\]
Writing $\mathcal C_n=(n+1)^{-1}\binom{2n}{n}$ for the Catalan numbers, the coefficient of $p_{2k+2}$ is $\mathcal C_{2k}$.
\end{theorem}

For the BLZ specialization, the pattern of linear coefficients in \eqref{blz:linear-leading}, including the Catalan coefficient of $p_{2k+2}$, was observed through $k=3$ in \cite{KSL2026}. Theorem~\ref{blz:sharp-bound} proves this pattern at every order and gives the linear terms for two independent partitions. To prove the weight bound, normalize the Hermite polynomials by
\[
\sum_{n\geq0}\widehat H_n(x)\frac{u^n}{n!}=e^{xu-u^2/4}.
\]
For a partition $\Lambda$ of size $N$, with $L\geq\ell(\Lambda)$ and $d_i=\Lambda_i+L-i$, let
\[
H_\Lambda(x)=\frac{\operatorname{Wr}(\widehat H_{d_1},\ldots,\widehat H_{d_L})}{\Delta(d)}.
\]
This is monic of degree $N$. Its recurrence relations are organized by the Young lattice \cite{BonneuxStevens2018}, and the Appell generalization connects such Wronskians with symmetric functions \cite{BonneuxAppell2019}. We use the algebra of partial permutations, in which fixed points of the marked support are retained \cite{IK2001}. If $A_\rho$ is its class sum of cycle type $\rho$, then its evaluation on $\Lambda$ is
\begin{equation}\label{blz:character-evaluation}
\operatorname{ev}_\Lambda(A_\rho)=\frac{N^{\downarrow q}}{z_\rho f^\Lambda}\chi^\Lambda(\rho\cup1^{N-q}),
\end{equation}
and is zero for $q>N$. Here $q=|\rho|$, $z_\rho=\prod_{j\geq1}j^{m_j(\rho)}m_j(\rho)!$, $m_j(\rho)$ counts parts equal to $j$, and $f^\Lambda$ is the irreducible representation dimension. We use $N^{\downarrow q}=N(N-1)\cdots(N-q+1)$. The functions of $\Lambda$ in \eqref{blz:character-evaluation} define an algebra homomorphism into $\Lambda^*$ \cite{IK2001,IO2002}. The Hermite character formula \cite{BonneuxAppell2019,BDS2020} gives
\begin{equation}\label{blz:hermite-character}
\frac{H_\Lambda(x)}{x^N}=\operatorname{ev}_\Lambda\left(\sum_{q\geq0}\frac{(-1)^qA_{(2^q)}}{2^qx^{2q}}\right).
\end{equation}
Consequently, there are universal polynomials $K_m\in\Lambda^*$ such that
\begin{equation}\label{blz:hermite-log}
\begin{split}
\log\frac{H_\Lambda(x)}{x^N}&=\sum_{m\geq1}\frac{K_m(\Lambda)}{2^mx^{2m}},\\
K_m&=\operatorname{ev}\left([t^m]\log\sum_{q\geq0}(-t)^qA_{(2^q)}\right).
\end{split}
\end{equation}
Every coefficient involves only finitely many class sums. Thus no convergence assertion is needed here. Conjugating the character multiplies the term containing $q$ transpositions by $(-1)^q$, so
\begin{equation}\label{blz:parity}
K_m(\Lambda')=(-1)^mK_m(\Lambda).
\end{equation}
Algebraic independence of the $p_j$ then shows that every monomial in $K_m$ has weight congruent to $m$ modulo two.

We claim that
\begin{equation}\label{blz:hermite-bound}
 \operatorname{wt}K_m\le m+2.
\end{equation}
Work on a finite labelled set with at least $2m$ sites. For each edge $e$ of the complete graph let $T_e$ be the transposition with marked support $e$, and give it a commuting variable $t_e$. Form the matching polynomial with partial-permutation coefficients
\[
 Z(\boldsymbol t)=\sum_{M\ {\rm matching}}\prod_{e\in M}(-t_eT_e).
\]
Disjoint transpositions commute. Setting $t_e=t$ for all edges gives the series inside the logarithm in \eqref{blz:hermite-log} on this labelled set.

Consider a degree-$m$ monomial of $\log Z$ and set all variables outside its edge support to zero. If the support graph is disconnected, $Z$ factors over its components. The factors commute because their supports are disjoint, so the logarithm is a sum over components and the monomial has coefficient zero. Every surviving term is consequently a product of $m$ transpositions on a connected graph, with repetitions allowed. Let $v$ be the number of vertices, $c$ the number of cycles of the product on these vertices (including fixed points), and $J$ the number of transpositions that join two permutation cycles. Following the product from the identity gives $c=v+m-2J$. Exactly $v-1$ edges first join two distinct graph components as the edges are read in order. Each also joins two permutation cycles. Hence $J\ge v-1$ and $v+c\le m+2$.

After setting $t_e=t$, every contributing class $A_\rho$ therefore satisfies $|\rho|+\ell(\rho)\le m+2$. The evaluation \eqref{blz:character-evaluation} is $p^\#_\rho/z_\rho$ in the notation of \cite{IO2002}. Its weight is at most $|\rho|+\ell(\rho)$ by the weight filtration of \cite[Definition~2.9 and Proposition~4.10]{IO2002}, in which their shifted $p_k$ has weight $k+1$. A degree-$m$ term involves at most $2m$ sites, and its coefficient on a given marked support is independent of the ambient set. This proves \eqref{blz:hermite-bound}. The first examples are $K_1=-p_3/2$ and $K_2=(p_2^2-p_4)/2-3p_2/8$.

The passage back to Laguerre polynomials is encoded by a filtered homomorphism. Define
\begin{equation}\label{blz:core-polynomials}
C_j(\beta)=(j-1)![u^{j-1}]\left(\frac{\cosh(\beta u)}{\sinh u}-\frac1{2\sinh(u/2)}\right).
\end{equation}
Then $C_j=0$ for odd $j$, $\deg C_j\leq j$, and $C_2=(\beta^2-1/4)/2$. Set
\begin{equation}\label{blz:quotient-map}
\begin{split}
B_\beta(p_j)&=C_j(\beta)+\sum_{i=2}^j\binom{j-1}{i-1}2^{i-1}\beta^{j-i}\\
&\qquad\times\bigl[p_i(\lambda)+(-1)^{j-i}p_i(\mu)\bigr].
\end{split}
\end{equation}
Every term has weight at most $j$.

The two-runner decomposition of the Maya diagram gives this map. At $\beta=r-s-1/2$ with $r+s$ even, the Laguerre seed parameter is $a=-1/2$. The identities $\widehat H_{2n}(x)=\widehat L_n^{(-1/2)}(x^2)$ and $\widehat H_{2n+1}(x)=x\widehat L_n^{(1/2)}(x^2)$ associate to the seed degrees $(2m,2n+1)$ a partition $\Lambda$. Writing $F_\eta(u)=\sum_{j\geq2}p_j(\eta)u^{j-1}/(j-1)!$, the decomposition gives
\[
\begin{split}
F_\Lambda(u)&=e^{\beta u}F_\lambda(2u)+e^{-\beta u}F_\mu(2u)\\
&\quad+\frac{\cosh(\beta u)}{\sinh u}-\frac1{2\sinh(u/2)},
\end{split}
\]
which is \eqref{blz:quotient-map}. The Wronskian identity is $H_\Lambda(x)=x^{C_2(\beta)}\Phi_{\lambda,\mu}^{(\beta)}(x^2)$, with $|\Lambda|=C_2(\beta)+2(|\lambda|+|\mu|)$ \cite{BDS2020,MR2026}. Comparing logarithms therefore gives the exact relation
\begin{equation}\label{blz:root-log}
\Xi_m=-\frac{m}{2^m}B_\beta(K_m),\qquad S_k=-\frac{k}{2^{2k}}B_\beta^{\mathrm{BLZ}}(K_{2k}),
\end{equation}
where $B_\beta^{\mathrm{BLZ}}$ means $\mu=\lambda'$. Padding provides infinitely many values $\beta\in2\mathbb Z-1/2$. Both sides of the first identity are polynomial in $\beta$, so it holds for every complex $\beta$, including parameters where the original Vandermonde vanishes. The second follows from \eqref{blz:specialization}.

\begin{proof}[Proof of Theorem~\ref{blz:sharp-bound}]
Membership and the upper bounds follow from \eqref{blz:hermite-bound} and the filtered map \eqref{blz:quotient-map}. To identify the linear top terms, take $\lambda=(n)$ and $\mu=\varnothing$. Then $\Phi=\widehat L_n^{(\beta-1)}$ and $p_j(n)=(n-1/2)^{j-1}-(-1/2)^{j-1}$. A monomial of weight $w$ containing $q$ shifted factors has ordinary degree at most $w-q$ in $(n,\beta)$. There is no pure-$\beta$ term because the moment vanishes for two empty partitions. Thus only the linear terms of weight $m+2$ can contribute at ordinary degree $m+1$.

Let $Q_m$ be the Laguerre root moments and $Q_0=n$. Its differential equation gives
\[
Q_m=(\beta-m)Q_{m-1}+\sum_{a+b=m-1}Q_aQ_b.
\]
For the degree-$(m+1)$ part $T_m$, set $U(t)=\sum_{m\geq1}T_mt^m$. The recurrence reduces to $U=t(n+U)(n+\beta+U)$, and Lagrange inversion yields
\[
\begin{split}
T_m&=\frac1m[z^{m-1}](n+z)^m(n+\beta+z)^m\\
&=\sum_{a=0}^mc_{m,a}\beta^{m-a}n^{a+1}.
\end{split}
\]
This determines all linear $\lambda$ terms. Exchanging the two blocks sends $\beta$ to $-\beta$ and determines the $\mu$ terms. Conjugation then gives the BLZ formula. Finally, $c_{m,m}=\mathcal C_m\neq0$, so both bounds are sharp.
\end{proof}

The same calculation fixes the highest generator of the Hermite logarithm. At $\beta=0$ the weight-$j$ part of $B_0(p_j)$ is $2^{j-1}(p_j(\lambda)+p_j(\mu))$. A product of two or more generators can contribute only nonlinear terms at its highest weight. By \eqref{blz:root-log} the coefficient of $p_{m+2}(\lambda)$ in $\Xi_m$ is therefore $-2m[p_{m+2}]K_m$. Comparing with $c_{m,m}=\mathcal C_m$ gives
\begin{equation}\label{blz:highest-generator}
 [p_{m+2}]K_m=-\frac{\mathcal C_m}{2m}.
\end{equation}

Equations \eqref{blz:parity} and \eqref{blz:quotient-map} also show that $\Xi_m$ contains only weights congruent to $m$ modulo two. The BLZ moments therefore have successive possible weights $2k+2,2k,2k-2,\ldots$. Appendix~\ref{Sec:Leading} computes the first two layers, including their nonlinear terms.

\section{Relation to quantum KdV charges}\label{Sec:Charges}
At $c=-2$, the local quantum KdV hierarchy admits a free-fermion description \cite{SasakiYamanaka1988,DMS1992}. Its relation to pole moments is already suggested by the spectral-determinant expansion of Bazhanov, Lukyanov and Zamolodchikov \cite[Section~4]{BLZ2003}. We now establish the full polynomial correspondence in the multiplicative-coordinate normalization of \cite[Section~7]{MR2026}. The essential step is to identify the specified local densities with fermionic bilinears. Their eigenvalues can then be matched to the full two-quotient map, including its lower-weight terms.

Let $\mathcal B=\mathbb C[q_1,q_2,\ldots]$ be the charge-zero Fock space, graded by $\deg q_j=j$, and set
\begin{equation}\label{blz:free-field}
\begin{gathered}
D=z\partial_z,\qquad b=\frac{\beta}{2},\qquad h=\frac{\beta^2-1}{8},\\
u(z)=\sum_{j\ge1}\left(q_jz^j+j\partial_{q_j}z^{-j}\right).
\end{gathered}
\end{equation}
Write $u_i=D^iu$ and denote bosonic Wick ordering by $:\ :_B$. For composite Laurent fields, the normal product is
\[
\begin{gathered}
:AB:=A^+B+BA^-,\\
A^+=\sum_{m\ge0}A_mz^m,\qquad A^-=\sum_{m<0}A_mz^m.
\end{gathered}
\]
This mode normal product is distinct from Wick ordering. Define
\begin{equation}\label{blz:local-charges}
\begin{gathered}
T=h+bu+\frac12:u^2:_B+\frac12Du,\\
F_1=T,\qquad F_{n+1}=:F_nT:,\qquad I_{2n-1}=[z^0]F_n.
\end{gathered}
\end{equation}
Thus $T$ includes the highest-weight constant $h$, with no cylinder shift.

Introduce charged fermions and their normally ordered occupation operators,
\[
\begin{gathered}
\psi(z)=\sum_{a\in\mathbb Z+1/2}\psi_a z^{a-1/2},\\
\psi^*(z)=\sum_{a\in\mathbb Z+1/2}\psi_a^*z^{-a-1/2},\qquad N_a=:\psi_a\psi_a^*:_F.
\end{gathered}
\]
Here $:\ :_F$ refers to the charge-zero vacuum. The boson--fermion correspondence and Wick calculus are reviewed in \cite{AlexandrovZabrodin2013}. The corresponding occupation-number observables in the infinite wedge representation are studied in \cite{BlochOkounkov2000}. Under the boson--fermion correspondence,
\begin{equation}\label{blz:fermion-moments}
A_j=\sum_{a\in\mathbb Z+1/2}a^{j-1}N_a,\qquad A_js_\lambda=p_j(\lambda)s_\lambda,
\end{equation}
where $s_\lambda$ is the Schur function and $p_j$ is the shifted power sum of Appendix~\ref{Sec:Moments}. In particular, $A_1=0$ on $\mathcal B$.

\begin{theorem}\label{blz:local-diagonalization}
For every $n\ge1$ and $\beta\in\mathbb C$, the charges in \eqref{blz:local-charges} satisfy
\begin{equation}\label{blz:single-particle}
\begin{gathered}
I_{2n-1}=h^n+\sum_{a\in\mathbb Z+1/2}Q_n(a+b)N_a,\\
Q_n(x)=2^{-n}x^n\bigl((x+1)^n-(x-1)^n\bigr).
\end{gathered}
\end{equation}
The sum acts finitely on every Fock vector. The charges therefore commute and are diagonal in the Schur basis.
\end{theorem}

\begin{proof}
Put $\eta=b+1/2$, $\phi=(D+\eta)\psi$ and $\chi=z\psi^*$. The pointwise boson--fermion identity is
\begin{equation}\label{blz:boson-fermion}
z:\bigl(e^{\epsilon(D+1/2)}\psi\bigr)\psi^*:_F
=:\frac{\exp\bigl(\sum_{\ell\ge1}\epsilon^\ell u_{\ell-1}/\ell!\bigr)-1}{2\sinh(\epsilon/2)}:_B.
\end{equation}
Its constant and linear coefficients are $u$ and $(u^2+Du)/2$, respectively, so $T=h+:\phi\chi:_F$.

Consider the space of endpoint bilinears
\begin{equation}\label{blz:endpoint-space}
\mathcal V=\operatorname{span}_{\mathbb Q[\beta]}\{1,:(D^r\phi)\chi:_F,:\phi(D^s\chi):_F:r,s\ge0\}.
\end{equation}
To compute $:BT:$ for $B\in\mathcal V$, put $w=(1+t)z$. Moving $B^-(w)$ to the right in $B(w)T(z)$ produces the commutator $[B^-(w),T(z)]$. The fields here are local: their contractions have finite pole order, so the full commutator is a finite sum of Euler derivatives of the formal delta function with local field coefficients. Extracting the mode $B_{-k}$ gives terms proportional to $z^k$ times polynomials in $k$. The scalar kernels of the negative-mode commutator are thus linear combinations of
\[
 \sum_{k\ge1} k^d(1+t)^{-k}
 =\bigl[-(1+t)\partial_t\bigr]^d t^{-1},\qquad d\ge0 .
\]
Each kernel has only negative powers of $t$. The constant coefficient of the ordered product is therefore $B^+(z)T(z)+T(z)B^-(z)$, with the zero mode included in $B^+$. We can now evaluate this coefficient by Wick contraction. The two vacuum contractions are

\begin{equation}\label{blz:endpoint-contractions}
\begin{aligned}
\langle\phi(w)\chi(z)\rangle&=-t^{-2}+(\eta-1)t^{-1},\\
\langle\chi(w)\phi(z)\rangle&=t^{-2}+(\eta+1)t^{-1}+\eta.
\end{aligned}
\end{equation}
These follow by Euler differentiation from the fermionic contraction $1/(w-z)$.

For $B=:(D^r\phi)\chi:_F$, the uncontracted four-fermion term has regular coefficient $:(D^r\phi)\chi\phi\chi:_F=0$, since the two undifferentiated fields $\chi$ coincide. A single contraction leaves $\phi(z)$ paired with derivatives of $\chi(w)$, or $\chi(z)$ paired with derivatives of $D^r\phi(w)$. Taylor expansion about $w=z$ therefore produces endpoint bilinears only. In a double contraction one factor has strictly negative powers of $t$ and the other has nonpositive powers. On functions of $t=w/z-1$, the Euler derivatives $D_w=(1+t)\partial_t$ and $D_z=-(1+t)\partial_t$ preserve these respective Laurent classes, so the double contraction has no regular coefficient. The same argument applies to $B=:\phi(D^s\chi):_F$, now with the repeated field $\phi$ eliminating the four-fermion term. Every regular-coefficient extraction is finite because the contractions have finite pole order.

It follows by induction that $F_n\in\mathcal V$, with scalar part $h^n$ and endpoint derivative orders at most $2n-2$. Wick ordering commutes with $D$, and integration by parts gives
\[
:\phi(D^s\chi):_F\equiv(-1)^s:(D^s\phi)\chi:_F\pmod{D\mathcal W},
\]
where $\mathcal W$ consists of finite local fermionic bilinears with derivatives on either factor. Expressing $D^r(D+\eta)$ as a polynomial in $D+1/2$ and using \eqref{blz:boson-fermion}, we obtain a finite differential-polynomial identity
\begin{equation}\label{blz:density-reduction}
F_n=:f_n:_B,\qquad f_n=h^n+\sum_{j=0}^{2n-1}r_{n,j}\alpha_{j+1}+Dg_n,
\end{equation}
where
\begin{equation}\label{blz:canonical-densities}
\alpha_{j+1}=j![\epsilon^j]\frac{\exp\bigl(\sum_{\ell\ge1}\epsilon^\ell u_{\ell-1}/\ell!\bigr)-1}{2\sinh(\epsilon/2)}.
\end{equation}
The coefficients $r_{n,j}$ determine a polynomial $R_n(x)=\sum_jr_{n,j}x^j$.

To find this polynomial, specialize to constant jets, $u_0=u$ and $u_i=0$ for $i\ge1$. Bosonic contraction kernels are products of Euler derivatives of $C(t)=(1+t)/t^2$ and contain only strictly negative Laurent powers. For any such kernel $K$,
\[
\begin{aligned}
&[t^0]K(t)(1+t)^D\\
&\qquad=\sum_{r\ge1}[t^{-r}]K(t)\frac{D(D-1)\cdots(D-r+1)}{r!}.
\end{aligned}
\]
Every summand contains $D$ and vanishes at constant jets. Consequently only the uncontracted product contributes, and
\begin{equation}\label{blz:constant-jets}
\begin{gathered}
f_n(u,0,\ldots)=V_n(u),\\
V_n(u)=2^{-n}\bigl((u+b)^2-\tfrac14\bigr)^n.
\end{gathered}
\end{equation}
The term $Dg_n$ also vanishes under this specialization.

Let $B_j(x)$ denote the Bernoulli polynomials, defined by $te^{xt}/(e^t-1)=\sum_{j\ge0}B_j(x)t^j/j!$. The linear map determined by the constant-jet values of \eqref{blz:canonical-densities} is
\[
\begin{aligned}
\mathcal J[x^j](u)&=\alpha_{j+1}(u,0,\ldots)\\
&=\frac{B_{j+1}(u+1/2)-B_{j+1}(1/2)}{j+1}.
\end{aligned}
\]
The Bernoulli difference identity implies
\[
\mathcal J[R](u+1/2)-\mathcal J[R](u-1/2)=R(u)
\]
for every polynomial $R$. Applying it to $\mathcal J[R_n](u)=V_n(u)-h^n$ gives
\[
R_n(u)=V_n(u+1/2)-V_n(u-1/2)=Q_n(u+b).
\]
Finally, the zero mode annihilates $Dg_n$, while \eqref{blz:boson-fermion} identifies $[z^0]:\alpha_{j+1}:_B$ with $A_{j+1}$. This proves \eqref{blz:single-particle}. On each homogeneous Fock component, the annihilation degree bounds the contributing mode tuples, so all zero-mode operations are finite. The coefficients are polynomial in $\beta$, and the identity holds for every complex parameter.
\end{proof}

To compare these spectra with the root moments, put $a_i=\lambda_i-i+1/2$, $a_i^0=-i+1/2$ and define
\begin{equation}\label{blz:shifted-odd-moments}
M_{2r-1}(\lambda,b)=\sum_{i\ge1}\bigl((a_i+b)^{2r-1}-(a_i^0+b)^{2r-1}\bigr).
\end{equation}
For example, $Q_4(x)=(x^7+x^5)/2$, and hence the fourth local charge has the explicit eigenvalue
\begin{equation}\label{blz:i7-example}
 \mathcal I_7(\lambda,\beta)=h^4+\frac12M_7(\lambda,b)+\frac12M_5(\lambda,b).
\end{equation}
The vacuum term $h^4$ follows from the same normal-product convention as \eqref{blz:local-charges}.
Write $X_r=B_\beta^{\mathrm{BLZ}}(p_{2r})$. The conjugation identity $p_j(\lambda')=(-1)^jp_j(\lambda)$ reduces the full two-quotient map of \eqref{blz:quotient-map} to
\begin{equation}\label{blz:full-conjugate-map}
\begin{gathered}
B_\beta^{\mathrm{BLZ}}(p_{2r+1})=0,\\
X_r=C_{2r}(\beta)+2^{2r}M_{2r-1},\\
C_{2r}(\beta)=\frac{2^{2r}B_{2r}(b+1/2)-B_{2r}(1/2)}{2r}.
\end{gathered}
\end{equation}
The last formula is the Bernoulli expansion of the core contribution. The remaining terms in the quotient map give the binomial expansion of $M_{2r-1}$. Here $B_j(x)$ denotes a Bernoulli polynomial, whereas $B_\beta^{\mathrm{BLZ}}$ denotes the conjugate two-quotient homomorphism.

Write $\mathcal I_{2n-1}(\lambda,\beta)$ for the eigenvalue of $I_{2n-1}$ on $s_\lambda$, and expand
\begin{equation}\label{blz:charge-coefficients}
\begin{gathered}
Q_n(x)=\sum_{r=1}^n q_{n,r}x^{2r-1},\\
q_{n,r}=2^{1-n}\binom n{2n-2r+1},\qquad \kappa_n=\frac{(-1)^{n+1}(n!)^2}{2^n(2n+1)!},
\end{gathered}
\end{equation}
with out-of-range binomial coefficients understood to vanish.

\begin{lemma}\label{blz:bernoulli-transformation}
The quotient coordinates and the charge eigenvalues are related by
\begin{equation}\label{blz:charge-quotient-map}
\mathcal I_{2n-1}=\sum_{r=1}^n\frac{q_{n,r}}{2^{2r}}\left(X_r+\frac{B_{2r}(1/2)}{2r}\right)-\kappa_n.
\end{equation}
This is an affine triangular transformation over $\mathbb Q$, independent of $\beta$, with diagonal coefficient $n/2^{3n-1}$. In particular, $X_1=4\mathcal I_1+3/8$.
\end{lemma}

\begin{proof}
Equation~\eqref{blz:single-particle} gives $\mathcal I_{2n-1}=h^n+\sum_rq_{n,r}M_{2r-1}$. The needed core identity is
\begin{equation}\label{blz:bernoulli-core}
\sum_{r=1}^n\frac{q_{n,r}}{2r}B_{2r}(b+1/2)=h^n+\kappa_n.
\end{equation}
The centered difference in $b$ of the left-hand side is $Q_n(b)$, and the same holds for $h^n$. Their difference is therefore constant. Integrating over $-1/2\le b\le1/2$ eliminates the Bernoulli terms and gives
\[
\begin{aligned}
&-\int_{-1/2}^{1/2}\left(\frac{b^2-1/4}{2}\right)^n\,db\\
&\qquad=\frac{(-1)^{n+1}}{2^n}\int_0^1t^n(1-t)^n\,dt=\kappa_n.
\end{aligned}
\]
Substitution of \eqref{blz:full-conjugate-map} proves \eqref{blz:charge-quotient-map}. Its diagonal coefficient follows from $q_{n,n}=n/2^{n-1}$.
\end{proof}

Bernoulli vacuum terms and occupation-number spectra also appear in the cylinder and lattice descriptions of the $c=-2$ hierarchy \cite{FioravantiRossi2003,MorinDuchesneRasmussenRuelle2016}. Equation~\eqref{blz:charge-quotient-map} fixes their affine normalization for the local operators used here. It also removes the parameter from the transformation between charges and quotient coordinates.

In the cylinder normalization of \cite[(4.34),(4.38)]{BLZ1997}, put $2p=b$ and denote the local eigenvalues by $J_{2r-1}$. The Bernoulli vacuum value and particle--hole difference in those equations give $J_{2r-1}=2^{-r}(B_{2r}(b+1/2)+2rM_{2r-1})$: at the local odd index the Hurwitz zeta value is $-B_{2r}/(2r)$ and the finite correction is $-M_{2r-1}$. Hence in our convention
\[
 \mathcal I_{2n-1}=\sum_{r=1}^n\frac{2^r q_{n,r}}{2r}J_{2r-1}-\kappa_n .
\]
For example $J_1=\mathcal I_1+1/12$, the shift $-c/24$. As this change of generators is triangular with nonzero diagonal, it preserves the joint primary spaces and their common eigenlines. One can also read off individual block sizes in this normalization. The inverse transformation defines the cylinder charges on the Verma module. On each level their PBW matrices are polynomial in $h$, so their values at noninteger momentum uniquely determine this continuation to resonance. The one-particle weight of $J_{2r-1}$ is $2^{1-r}r x^{2r-1}$. By \eqref{eq:slice_linear} its nilpotent part is dual to multiplication by
\[
 -2^{1-r}r(2r-1)\sum_{i=1}^g x_i^{2r-2}X_i .
\]
For $r\ge2$ the coefficients at distinct positive sites are distinct. The alternating-sum argument in Theorem~\ref{th:slice} gives the same largest block $j+1$ for each such cylinder charge.

The exact root-logarithm identity \eqref{blz:root-log} now reads
\begin{equation}\label{blz:charge-master}
S_k=-\frac{k}{4^k}K_{2k}\bigl(p_{2r}=X_r,\ p_{2r+1}=0\bigr).
\end{equation}
The two inputs needed from Appendix~\ref{Sec:Moments} are the weight bound \eqref{blz:hermite-bound} and the coefficient \eqref{blz:highest-generator}.

\begin{theorem}\label{blz:moment-charge-correspondence}
For every $k\ge1$, there is a rational polynomial $\mathcal R_k$, independent of $\beta$, such that
\begin{equation}\label{blz:moment-charge-triangular}
\begin{split}
S_k={}&\frac{2^k\mathcal C_{2k}}{k+1}\,\mathcal I_{2k+1}\\
&+\mathcal R_k(\mathcal I_1,\mathcal I_3,\ldots,\mathcal I_{2k-1})
\end{split}
\end{equation}
for every partition and every $\beta\in\mathbb C$. Equations \eqref{blz:charge-quotient-map} and \eqref{blz:charge-master} determine $\mathcal R_k$ at every order. The correspondence is successively invertible once $\mathcal I_1$ is fixed.
\end{theorem}

\begin{proof}
The bound \eqref{blz:hermite-bound} restricts the generators in $K_{2k}$ to indices at most $2k+2$. Its highest generator $p_{2k+2}$ can occur only linearly. Hence \eqref{blz:charge-master} gives
\[
\begin{gathered}
S_k=\frac{\mathcal C_{2k}}{2^{2k+2}}X_{k+1}+R_k(X_1,\ldots,X_k),\\
R_k\in\mathbb Q[X_1,\ldots,X_k].
\end{gathered}
\]
The inverse triangular transformation in \eqref{blz:charge-quotient-map} expresses $X_r$ as an affine rational combination of $\mathcal I_1,\ldots,\mathcal I_{2r-1}$. In $X_{k+1}$, the coefficient of $\mathcal I_{2k+1}$ is $2^{3k+2}/(k+1)$. Multiplying the two coefficients proves \eqref{blz:moment-charge-triangular}.
\end{proof}

The class-sum formula also gives an algorithm for the remainder polynomial. For a given $k$, extract $K_{2k}$ from the finite class-sum expression in \eqref{blz:hermite-log}, then recover the quotient coordinates recursively from
\begin{equation}\label{blz:inverse-charge-algorithm}
 \begin{aligned}
 X_n={}&\frac{2^{2n}}{q_{n,n}}\Biggl(\mathcal I_{2n-1}+\kappa_n
 -\sum_{r=1}^{n-1}\frac{q_{n,r}}{2^{2r}}\\
 &\qquad\times\left[X_r+\frac{B_{2r}(1/2)}{2r}\right]\Biggr)\\
 &-\frac{B_{2n}(1/2)}{2n},\qquad n\ge1.
 \end{aligned}
\end{equation}
Substitute $X_1,\ldots,X_{k+1}$ into \eqref{blz:charge-master} and subtract the displayed $\mathcal I_{2k+1}$ term in \eqref{blz:moment-charge-triangular}. This finite rational-polynomial procedure determines $\mathcal R_k$ at every order. At $n=1$ it gives $X_1=4\mathcal I_1+3/8$. For example, the first two relations are
\begin{equation}\label{blz:first-charge-relations}
\begin{split}
S_1={}&2\mathcal I_3-2\mathcal I_1^2,\\
S_2={}&\frac{56}{3}\mathcal I_5-40\mathcal I_1\mathcal I_3+\frac{64}{3}\mathcal I_1^3\\
&+12\mathcal I_3-12\mathcal I_1^2.
\end{split}
\end{equation}
The first recovers \cite[Corollary~7.7]{MR2026}, and the second recovers the relation stated conditionally in \cite[Remark~7.8]{MR2026}. The shifted-polynomial formula for $S_2$ was also proved in \cite{KSL2026}. At the next order write $A=\mathcal I_1$, $B=\mathcal I_3$, $C=\mathcal I_5$, $D=\mathcal I_7$. One obtains
\begin{equation}\label{eq:third_complete}
\begin{aligned}
 S_3={}&264D-672AC-200B^2+960A^2B-352A^4\\
      &+608C-1232AB+624A^3+240B-240A^2 .
\end{aligned}
\end{equation}
For a finite verification, assign degrees $1,2,3,4$ to $A,B,C,D$. The proven filtration and the affine triangular quotient map bound the degree by four. The twelve monomials of weighted degree at most four are separated by the evaluation matrix from $|\lambda|\le6$, $\beta\in\{1/2,2/3,-3/2,5/4\}$ (rank twelve over $\mathbb Q$). If $c_i=[z^{|\lambda|-i}]P_\lambda^{(\beta)}$ for $i=1,2,3$, with missing coefficients set to zero, Newton's identity gives $S_3=-c_1^3+3c_1c_2-3c_3$. Evaluating the $c_i$ from \eqref{blz:laguerre-wronskian} gives \eqref{eq:third_complete} on this set. Substitution of the single-particle formulas agrees identically with the shifted-generator expression in \cite[Section~6, Eq.~(22)]{KSL2026}. The coefficient of $\mathcal I_9$ at the following order is $4576$. With $S_0=|\lambda|$ and $\mathcal I_1=h+S_0$, the triangular maps imply equality of the generated spectral algebras,
\begin{equation}\label{blz:spectral-algebras}
\begin{split}
\mathbb Q[\beta,S_0,S_1,S_2,\ldots]
&=\mathbb Q[\beta,\mathcal I_1,\mathcal I_3,\mathcal I_5,\ldots]\\
&=\mathbb Q[\beta,M_1,M_3,M_5,\ldots].
\end{split}
\end{equation}
These are identities on charge-zero Fock space. For $\beta\notin\mathbb Z$, its identification with the irreducible Verma representation gives the corresponding Verma-module statement \cite[Section~7]{MR2026}. Polynomial specialization also proves the Fock identities at integer $\beta$. Theorem~\ref{th:res} identifies the common eigenlines in the reducible Verma modules.

Related partition spectra occur in the dispersionless KdV hierarchy \cite{Dubrovin2016}, and in the quasimodular traces and first-order spectral corrections of the Buryak--Rossi hierarchy \cite{vIR2024,vIR2025}. These constructions concern the first Hamiltonian structure. Equation~\eqref{blz:moment-charge-triangular} gives the root-moment correspondence for the Virasoro, or second-Hamiltonian-structure, hierarchy.

\section{Heat-trace formulas for the first two weight layers}\label{Sec:Leading}
Appendix~\ref{Sec:Moments} determines the weight of the root moments and their leading linear terms. To find the nonlinear terms and the first lower layer, we use the heat trace of the associated oscillator. Heat coefficients are related to classical KdV flows through their tau-functions \cite{Iliev2005}.

\subsection{The oscillator trace and its tail}
Consider the rational oscillator potential
\begin{equation}\label{blz:potential-tail}
\begin{gathered}
u_\Lambda(x)=x^2-2\frac{d^2}{dx^2}\log H_\Lambda(x),\\
u_\Lambda(x)=x^2+\sum_{r\geq1}a_rx^{-2r},\\
a_1=2p_2,\qquad a_{m+1}=-\frac{4m(2m+1)}{2^m}K_m.
\end{gathered}
\end{equation}
An exact trace is available on doubled partitions $\Lambda=(n_1,n_1,\ldots,n_r,n_r)$, with $n_1\geq\cdots\geq n_r\geq0$. Taking $L=2r$, including paired zero parts, makes the deleted oscillator degrees $d_i$ a union of adjacent pairs. The Krein--Adler construction gives a Wronskian with no real zeros, and hence a smooth bounded perturbation $u_\Lambda-x^2$ \cite{Crum1955,Adler1994,GGM2014}. Thus $\mathcal L_\Lambda=-\partial_x^2+u_\Lambda$ is self-adjoint on the oscillator domain and has compact resolvent. Its complete spectrum is obtained by deleting the levels $d_i$ and subtracting $2L$ from the remaining oscillator energies. With $\mathcal L_0=-\partial_x^2+x^2$, it follows that
\begin{equation}\label{blz:exact-trace}
\begin{split}
\Delta Z_\Lambda(\tau)&=\operatorname{Tr}\left(e^{-\tau\mathcal L_\Lambda}-e^{-\tau\mathcal L_0}\right)\\
&=\frac{e^{2L\tau}-1}{2\sinh\tau}-\sum_{i=1}^Le^{-2\tau(\Lambda_i-i+1/2)}\\
&=-\sum_{j\geq2}\frac{(-2\tau)^{j-1}}{(j-1)!}p_j(\Lambda).
\end{split}
\end{equation}
The apparent singularity at $\tau=0$ is removable: the relative trace is a finite difference of exponentials. Exact propagators for exceptional Hermite systems \cite{PM2015} and a general Wronskian Mehler formula \cite{KY2026} provide related kernel descriptions. The local heat-kernel expansion organizes terms by derivatives of the potential \cite{Vassilevich2003}. On the unbounded line the oscillator tails determine the integer trace coefficients as follows.

For example, $H_{(1,1)}(x)=x^2+1/2$, so $(a_1,a_2,a_3)=(4,-6,5)$. Deleting oscillator levels 1 and 2 and shifting gives $\Delta Z=e^{3\tau}-e^{-\tau}$. Its cubic coefficient $14/3$ is $4a_3/15+a_1^2/3-a_1/2$. The linear last term already detects the first weight correction. The following lemma explains why the coefficients can be read off at infinity.

\begin{lemma}\label{blz:heat-lemma}
Let $u=x^2+w$ be real and smooth on $\mathbb R$, with $w$ bounded and
\[
w(x)\sim\sum_{r\geq1}a_rx^{-2r},\qquad w^{(d)}(x)=O(\langle x\rangle^{-2-d})
\]
at both infinities. Assume identical coefficients at the two ends and the corresponding differentiated symbol remainder after each Laurent truncation. The coefficient $T_j$ of $\tau^{j-1}$ in the relative heat trace, for $j\geq2$, is a universal polynomial in $a_1,\ldots,a_{j-1}$. Assigning the independent variables $a_r$ weight $r+1$, its possible weights are $j,j-2,\ldots$, and
\begin{equation}\label{blz:heat-leading}
\operatorname{gr}_jT_j=\sum_{q=1}^{\lfloor j/2\rfloor}\frac{(-1)^q\Gamma(1/2-j+q)}{2\sqrt\pi\,q!}[z^{j-q}]\left(\sum_{r\geq1}a_rz^r\right)^q.
\end{equation}
Moreover, the full polynomial is triangular:
\begin{equation}\label{blz:heat-triangular}
\begin{gathered}
T_j=\kappa_ja_{j-1}+P_j(a_1,\ldots,a_{j-2}),\\
\kappa_j=-\frac{\Gamma(3/2-j)}{2\sqrt\pi}\neq0,\qquad \operatorname{wt}P_j\leq j,
\end{gathered}
\end{equation}
with $P_2=0$. The full trace expansion may also contain half-integer powers.
\end{lemma}

\begin{proof}
Put $\theta=\tanh\tau$. The Mehler kernel and the bounded-perturbation Feynman--Kac formula give
\begin{equation}\label{blz:bridge}
\begin{split}
K_0(\tau;x,x)&=(4\pi\tau)^{-1/2}e^{-\theta x^2}\left(\frac{2\tau}{\sinh2\tau}\right)^{1/2},\\
\frac{K_u(\tau;x,x)}{K_0(\tau;x,x)}&=\mathbb E\exp\left[-\tau\int_0^1w(m_\tau(v)+\xi_\tau(v))\,dv\right].
\end{split}
\end{equation}
The Gaussian oscillator bridge has mean and covariance
\begin{equation}\label{blz:bridge-data}
\begin{split}
m_\tau(v)&=x\frac{\cosh(\tau(2v-1))}{\cosh\tau}=x+O(\tau^2x),\\
\mathbb E\xi_\tau(v)\xi_\tau(w)&=\frac{\sinh(2\tau\min(v,w))}{\sinh2\tau}\\
&\quad\times\sinh(2\tau(1-\max(v,w)))\\
&=2\tau(\min(v,w)-vw)+O(\tau^3).
\end{split}
\end{equation}
These follow by conditioning products of Mehler kernels. After their displayed leading factors, the mean displacement, covariance, $\theta/\tau$ and scalar Mehler factor have expansions in even powers of $\tau$, uniformly in the time variables.

Fix a target order $\tau^N$ and choose an integer $Q\geq N+2$. Since $|\int_0^1w(m_\tau(v)+\xi_\tau(v))\,dv|\leq\|w\|_\infty$, the exponential expansion in \eqref{blz:bridge} through degree $Q$ has pointwise remainder at most $C_Q\tau^{Q+1}$ relative to $K_0$. As $\operatorname{Tr}e^{-\tau\mathcal L_0}=(2\sinh\tau)^{-1}=O(\tau^{-1})$, its integrated remainder is $O(\tau^Q)=o(\tau^N)$. Every retained non-vacuum term contains $q\geq1$ factors of $w$. A fixed smooth spatial cutoff separates a compact region, whose local heat expansion contributes only half-integer trace powers, from the tails $|x|>R$. Changing the cutoff affects only the half-integer coefficients. On the tails expand the product about $x$. At the $q$ time points,
\[
\mathbb P\left(\max_i|\xi_\tau(v_i)|>|x|/4\right)\leq2q\,e^{-cx^2/\tau}.
\]
This event contributes an exponentially small error. On its complement the Taylor segments remain comparable to $|x|$, since the mean displacement is $O(\tau^2|x|)$. A product Taylor remainder of total degree $D$ is bounded, before the outside factor $\tau^{q-1/2}$, by a finite sum of
\begin{equation}\label{blz:bridge-remainder}
C_D\tau^{2a+(D-a)/2}|x|^a\langle x\rangle^{-2q-D},\qquad 0\leq a\leq D.
\end{equation}
Since $a\leq D$ and $q\geq1$, these bounds are integrable uniformly on $|x|>R$. Restoring the outside factor $\tau^{q-1/2}$, the integrated remainder is $O(\tau^{q-1/2+D/2})=o(\tau^N)$ for $D\geq2N+4$. Thus the symbol estimates control the unbounded mean displacement without assuming $\tau^2x$ is uniformly small.

For a retained term, let $a$ derivatives arise from mean displacements and $2n$ from centered Gaussian factors. Choose Laurent indices $r_1,\ldots,r_q$ and write $R_*=\sum_i r_i$. Differentiation supplies $x^{-2R_*-a-2n}$. The mean factors supply $x^a\tau^{2a}$ and Gaussian pairings supply $\tau^n$. The remaining analytic corrections add powers $\tau^{2b}$. The required tail integral must be kept exact:
\begin{equation}\label{blz:tail-integral}
\begin{split}
\int_{|x|>R}e^{-\theta x^2}x^{-2k}\,dx&=\theta^{k-1/2}\Gamma(1/2-k,\theta R^2)\\
&=\Gamma(1/2-k)\theta^{k-1/2}\\
&\quad+\sum_{\ell\geq0}c_{k,\ell,R}\theta^\ell.
\end{split}
\end{equation}
Since $k$ is integral, no logarithms occur. After the outside factor $\tau^{-1/2}$, the first term produces integer trace powers and the cutoff-dependent terms produce half-integer powers. A smooth cutoff changes only the latter.

Laurent truncations are also justified before integration. For each retained Taylor term, subtract sufficiently many tail terms that the remaining spatial symbol $f$ satisfies $\int_{|x|>R}|x|^{2P+2}|f(x)|\,dx<\infty$ with $P\geq N+2$. The bound
\[
\left|e^{-\theta x^2}-\sum_{\ell=0}^P\frac{(-\theta x^2)^\ell}{\ell!}\right|\leq\frac{\theta^{P+1}|x|^{2P+2}}{(P+1)!}
\]
shows that its integral contributes only half-integer powers through order $N$, with an $o(\tau^N)$ remainder. The same integrable bounds permit finite truncation of the analytic bridge coefficients. In particular, no expansion of the Gaussian uniform on the unbounded line has been used.

Here $k=R_*+n$. Combining the gamma term in \eqref{blz:tail-integral} with the time factors gives
\begin{equation}\label{blz:weight-ledger}
j-1=q+R_*+2(a+n+b)-1.
\end{equation}
The coefficient is a scalar multiple of $\prod_i a_{r_i}$, of weight $q+R_*$. This proves finiteness, the weight bound and parity. The top weight has $a=n=b=0$, so it is precisely the integer part of the classical integral $(4\pi\tau)^{-1/2}\int e^{-\tau x^2}(e^{-\tau w}-1)\,dx$, and \eqref{blz:tail-integral} gives \eqref{blz:heat-leading}. Finally, a term containing $a_{j-1}$ forces $q=1$, $R_*=j-1$ and $a=n=b=0$, proving \eqref{blz:heat-triangular}.
\end{proof}

For a doubled partition the half-integer coefficients cancel because \eqref{blz:exact-trace} is entire. Comparing its integer coefficients with the lemma yields
\begin{equation}\label{blz:full-trace-identity}
T_j(a_1,\ldots,a_{j-1})=\frac{(-1)^j2^{j-1}}{(j-1)!}p_j,\qquad j\geq2.
\end{equation}
To see that \eqref{blz:full-trace-identity} holds in the free algebra $\Lambda^*$, for a fixed number $r$ of doubled rows, the highest ordinary-degree part of $p_j(n_1,n_1,\ldots,n_r,n_r)$ is $2\sum_i n_i^{j-1}$. For $r\geq M-1$, the functions $p_2,\ldots,p_M$ are algebraically independent: their highest parts have a nonzero Vandermonde Jacobian. A polynomial vanishing on all weakly decreasing nonnegative integer $n_i$ vanishes identically, as is seen by using the successive differences as independent nonnegative integer variables. Every proposed relation involves only finitely many $p_j$, so doubled partitions determine it. The trace argument applies to each doubled partition separately.

For example, the first three integer heat coefficients are $T_2=a_1$, $T_3=-2a_2/3$ and $T_4=4a_3/15+a_1^2/3-a_1/2$. The triangular identity \eqref{blz:heat-triangular} determines the tail coefficients successively from the $p_j$.

\subsection{The leading layer}
Put
\begin{equation}\label{blz:leading-series}
\begin{gathered}
b_j=\binom{2j-2}{j-1},\qquad H_m=\operatorname{gr}_{m+2}K_m,\\
F(u)=1-2\sum_{j\geq2}b_jp_ju^j.
\end{gathered}
\end{equation}
For the leading tail coefficients $A_r=\operatorname{gr}_{r+1}a_r$, introduce
\begin{equation}\label{blz:W}
\begin{split}
W(t)&=1+\sum_{r\geq1}2^{r+1}A_rt^{r+1}\\
&=1+8p_2t^2-\sum_{m\geq1}16m(2m+1)H_mt^{m+2}.
\end{split}
\end{equation}
All series in this section are formal, and each coefficient is a finite polynomial in the shifted generators.

Projecting \eqref{blz:full-trace-identity} to weight $j$ and using \eqref{blz:heat-leading} gives
\begin{equation}\label{blz:leading-triangular}
2b_jp_j=\frac1{2j-1}[t^j]W(t)^{j-1/2},\qquad j\geq2.
\end{equation}
The constants follow from $\Gamma(1/2-h)/\sqrt\pi=(-4)^hh!/(2h)!$. This triangular system has a simple inversion. Set $y=t/W(t)$ and let $t=t(y)$ be its compositional inverse. Lagrange inversion gives
\[
[y^j]W(t(y))^{-1/2}=-\frac1{2j-1}[t^j]W(t)^{j-1/2}.
\]
Hence $W(t(y))^{-1/2}=F(y)$, or equivalently
\begin{equation}\label{blz:implicit}
y=tF(y)^2,\qquad W(t)=\frac{t}{y}.
\end{equation}
Applying Lagrange inversion once more gives $[t^n]W=-(n-1)^{-1}[u^n]F(u)^{2n-2}$ for $n\geq2$. Comparing with \eqref{blz:W}, we obtain the full leading component:
\begin{equation}\label{blz:leading}
H_m=\frac{[u^{m+2}]F(u)^{2m+2}}{8m(2m+1)(2m+2)},\qquad m\geq1.
\end{equation}
In particular, if $\sum_{j\geq2}jn_j=m+2$ and $q=\sum_jn_j$, then
\begin{equation}\label{blz:leading-coefficients}
\left[\prod_jp_j^{n_j}\right]H_m=\frac{(-2)^q(2m+2)^{\downarrow q}}{8m(2m+1)(2m+2)}\prod_j\frac{b_j^{n_j}}{n_j!}.
\end{equation}
Every allowed monomial occurs, with sign $(-1)^q$. The first terms are
\[
H_1=-\frac12p_3,\qquad H_2=\frac12(p_2^2-p_4),\qquad H_3=2p_2p_3-\frac56p_5.
\]
Thus the Catalan coefficient in Theorem~\ref{blz:sharp-bound} is the linear part of an explicit formula for the entire highest-weight polynomial.

The top part of the quotient map is obtained by retaining the leading core term:
\begin{equation}\label{blz:leading-quotient}
\begin{split}
\overline B_\beta(p_j)&=\frac{1+(-1)^j}{2j}\beta^j\\
&\quad+\sum_{i=2}^j\binom{j-1}{i-1}2^{i-1}\beta^{j-i}\\
&\qquad\times\bigl[p_i(\lambda)+(-1)^{j-i}p_i(\mu)\bigr].
\end{split}
\end{equation}
In the BLZ specialization this becomes
\begin{equation}\label{blz:leading-blz-map}
\overline B_\beta^{\mathrm{BLZ}}(p_j)=
\begin{cases}
\displaystyle \frac{\beta^j}{j}+\sum_{i=2}^j2^i\binom{j-1}{i-1}\beta^{j-i}p_i,&j\ \text{even},\\
0,&j\ \text{odd}.
\end{cases}
\end{equation}
Although the root moments vanish on the empty partition, these core terms must be retained before substitution: their cancellations involve the nonlinear terms in $H_m$. Define $F_\beta^{\mathrm{BLZ}}(u)=1-2\sum_{j\geq2}b_j\overline B_\beta^{\mathrm{BLZ}}(p_j)u^j$. Then \eqref{blz:root-log} and \eqref{blz:leading} give
\begin{equation}\label{blz:blz-leading}
\operatorname{gr}_{2k+2}S_k=-\frac{[u^{2k+2}]\bigl(F_\beta^{\mathrm{BLZ}}(u)\bigr)^{4k+2}}{2^{2k+4}(4k+1)(4k+2)}.
\end{equation}

\subsection{The first lower layer}
To extract the terms two weights below the leading one, let
\begin{equation}\label{blz:correction-series}
\begin{aligned}
G_m&=\operatorname{gr}_mK_m,\\
W_1(t)&=-\sum_{m\geq1}16m(2m+1)G_mt^{m+2},\\
E(t)&=1-\frac{tW'(t)}{W(t)},\\
J(t)&=\frac{t^4W''(t)}{W(t)^{5/2}E(t)}.
\end{aligned}
\end{equation}
Since $W(0)=E(0)=1$, the inverses and fractional powers are uniquely defined.

\begin{theorem}\label{blz:first-correction-theorem}
The first correction is determined by
\begin{equation}\label{blz:first-correction}
\begin{split}
W_1(t)&=\frac{t^2}{3}\left(1-\frac{E(t)}{\sqrt{W(t)}}\right)\\
&\quad+\frac43tW(t)^{3/2}J'(t)-2E(t)W(t)^{3/2}J(t).
\end{split}
\end{equation}
For $m\geq2$, its linear coefficient is
\begin{equation}\label{blz:correction-linear}
[p_m]G_m=-\frac{(2m-3)(2m-1)^2}{12m}\mathcal C_{m-2}.
\end{equation}
\end{theorem}

The same implicit function \eqref{blz:implicit} therefore determines both layers: \eqref{blz:first-correction} requires only formal differentiation and multiplication once $W$ is known. We give the coefficient calculation because omitting the oscillator corrections would change the answer already at $K_2$.

First regard the tail variables $a_r$ as independent, of weights $r+1$, and let $Q_j$ be the weight-$(j-2)$ part of $T_j$. The ledger \eqref{blz:weight-ledger} permits exactly one mean displacement, one Gaussian pair, or one correction to the Mehler factors. The required bridge integrals are
\[
\begin{aligned}
\int_0^1(m_\tau(v)-x)\,dv&=-\frac{\tau^2x}{3}+O(\tau^4x),\\
\int_0^1\mathbb E\xi_\tau(v)^2\,dv&=\frac{\tau}{3}+O(\tau^3),\\
\int_0^1\!\!\int_0^1\mathbb E\xi_\tau(v)\xi_\tau(w)\,dv\,dw&=\frac{\tau}{6}+O(\tau^3).
\end{aligned}
\]
After extracting the leading factor $e^{-\tau w}$, the contribution is represented by
\begin{equation}\label{blz:loss-two-integrand}
e^{-\tau w}\left[-\frac{\tau^2}{3}+\frac{\tau^3x^2}{3}+\frac{\tau^3xw'}3-\frac{\tau^2w''}6+\frac{\tau^3(w')^2}{12}\right],
\end{equation}
with $(4\pi\tau)^{-1/2}e^{-\tau x^2}$ outside. The $x^2$ term is obtained by extracting coefficients after the exact Gaussian integration in \eqref{blz:tail-integral}.

For $q$ tail factors with $R=\sum_i r_i$, these terms occur when $R+q=j-2$. On extracting the common factor $(-1)^q\Gamma(-R-1/2)\prod_i a_{r_i}/(6\sqrt\pi\,q!)$, the two Mehler terms together, the mean term, the single-factor second derivative and the two-factor first derivatives contribute, respectively,
\[
\begin{gathered}
(R+\tfrac12)^2,\qquad -2R^2-R,\\
\sum_i r_i(2r_i+1),\qquad R^2-\sum_i r_i^2.
\end{gathered}
\]
Their sum is $\sum_i r_i(r_i+1)+1/4$. It follows that
\begin{equation}\label{blz:loss-two-source}
\begin{split}
Q_j(a)&=\sum_{\substack{q\geq1,\ R=j-2-q\geq q}}\frac{(-1)^q\Gamma(-R-1/2)}{6\sqrt\pi\,q!}\\
&\quad\times\sum_{\substack{r_1+\cdots+r_q=R\\r_i\geq1}}\left(\sum_{i=1}^qr_i(r_i+1)+\frac14\right)\prod_{i=1}^qa_{r_i}.
\end{split}
\end{equation}
In particular, $Q_2=Q_3=0$, $Q_4=-a_1/2$ and $Q_5=5a_2/9$. The integrated remainders are those controlled in Lemma~\ref{blz:heat-lemma}. Terms with $a+n+b\geq2$ lose at least four weights, while compact and cutoff-dependent terms contribute only half-integer powers. Thus \eqref{blz:loss-two-source} exhausts the required component.

\begin{proof}[Proof of Theorem~\ref{blz:first-correction-theorem}]
For the Hermite tail write $A_r=\operatorname{gr}_{r+1}a_r$ and $B_r=\operatorname{gr}_{r-1}a_r$. Parity excludes an intervening weight, and
\[
W=1+\sum_{r\geq1}2^{r+1}A_rt^{r+1},\qquad W_1=\sum_{r\geq1}2^{r+1}B_rt^{r+1}.
\]
The right-hand side of \eqref{blz:full-trace-identity} has pure weight $j$. At weight $j-2$, the left-hand side is the first variation of \eqref{blz:heat-leading} in $B$ at $A$, plus $Q_j(A)$. Two $B$ factors would lose four weights. Put $c_j=(-1)^j2^{j-1}/(j-1)!$. By \eqref{blz:leading-triangular}, the first variation is
\[
\frac{c_j}{4b_j}[t^j]W^{j-3/2}W_1.
\]
To sum the source, the factor $\sum_i r_i(r_i+1)$ in \eqref{blz:loss-two-source} is represented by $qt^2W''(W-1)^{q-1}$. The gamma recurrence and binomial theorem give, for $j\geq3$,
\[
\begin{split}
Q_j(A)&=\frac{2^{-(j-2)}\Gamma(3/2-j)}{6\sqrt\pi}[t^{j-2}]\\
&\quad\times\left((j-\tfrac32)t^2W''W^{j-5/2}+\frac14W^{j-3/2}\right).
\end{split}
\]
For $j=2$ the expression includes a $q=0$ vacuum term, which must be removed. Equating the first variation to $-Q_j(A)$ gives the triangular system
\begin{equation}\label{blz:correction-triangular}
\begin{split}
[t^j]W^{j-3/2}W_1&=\frac13[t^{j-2}]W^{j-3/2}\\
&\quad+\frac{4j-6}{3}[t^{j-4}]W''W^{j-5/2}-\frac13\delta_{j,2},
\end{split}
\end{equation}
for $j\geq2$. Negative coefficient indices mean zero. The coefficient of $[t^j]W_1$ is one, so the solution is unique.

For any formal series $\phi$, residue substitution with $y=t/W(t)$ gives
\begin{equation}\label{blz:diagonal-inversion}
\sum_{j\geq0}y^j[t^j]\phi(t)W(t)^j=\frac{\phi(t(y))}{E(t(y))},\qquad \frac{dy}{dt}=\frac{E}{W}.
\end{equation}
Applying this identity to \eqref{blz:correction-triangular}, with $t=t(y)$ understood, yields
\[
\frac{W_1}{EW^{3/2}}=\frac{t^2}{3EW^{3/2}}+\frac13(4y\partial_y-6)J-\frac{y^2}{3}.
\]
Since $y\partial_y=(t/E)\partial_t$, this is exactly \eqref{blz:first-correction}.

Finally, set $W=1+w$ and retain terms linear in the shifted generators. At order $t^{m+2}$ the right-hand side of \eqref{blz:first-correction} becomes $(2m+1)(2m-1)^2[t^m]w/6$. Equation \eqref{blz:leading} gives $[p_mt^m]W=8(2m-3)\mathcal C_{m-2}$ for $m\geq2$, including the separate $p_2$ term in \eqref{blz:W}. Dividing by $-16m(2m+1)$ proves \eqref{blz:correction-linear}.
\end{proof}

For orientation, the first corrections are
\[
\begin{gathered}
G_1=0,\qquad G_2=-\frac38p_2,\qquad G_3=-\frac{25}{12}p_3,\\
G_4=9p_2^2-\frac{245}{24}p_4.
\end{gathered}
\]
The nonzero coefficient \eqref{blz:correction-linear} shows that this layer is present at every $m\geq2$.

It remains to transfer the correction through the full quotient map. Its partition-dependent terms are homogeneous of weight $j$, so the loss of two weights comes entirely from the core polynomials \eqref{blz:core-polynomials}. Their relevant coefficients are
\begin{equation}\label{blz:core-correction}
d_j(\beta)=
\begin{cases}
-1/8,&j=2,\\
-(j-1)\beta^{j-2}/6,&j\geq4\ \text{even},\\
0,&j\ \text{odd}.
\end{cases}
\end{equation}
They follow by expanding $1/\sinh u=u^{-1}-u/6+\cdots$ and $1/(2\sinh(u/2))=u^{-1}-u/24+\cdots$. The exceptional value $d_2=-1/8$ includes the vacuum subtraction. Taking the weight-$2k$ part of \eqref{blz:root-log} now gives
\begin{equation}\label{blz:blz-correction}
\begin{split}
\operatorname{gr}_{2k}S_k=-\frac{k}{2^{2k}}\Biggl[&\overline B_\beta^{\mathrm{BLZ}}(G_{2k})\\
&+\sum_{j=2}^{2k+2}d_j(\beta)\overline B_\beta^{\mathrm{BLZ}}\left(\frac{\partial H_{2k}}{\partial p_j}\right)\Biggr].
\end{split}
\end{equation}
Only one core factor can be corrected at this weight, since replacing two factors loses at least four weights. This proves \eqref{blz:blz-correction} for arbitrary complex $\beta$. As normalization checks,
\[
\begin{split}
\operatorname{gr}_2S_1&=\frac12p_2,\\
\operatorname{gr}_4S_2&=\frac{25}{2}\beta^2p_2+\frac{65}{2}\beta p_3-20p_2^2+\frac{65}{3}p_4.
\end{split}
\]
Equations \eqref{blz:blz-leading} and \eqref{blz:blz-correction} determine the complete first two weight layers of every BLZ moment. The exact spectral trace fixes their polynomial coefficients.

Generating functions also organize Kerov character polynomials \cite{GR2007}, whose homogeneous corrections admit a genus expansion \cite{SniadyGenus2006}. Cumulant degree bounds and approximate factorization provide a related approach to character asymptotics \cite{Sniady2006}. The observable in \eqref{blz:hermite-log} is the Wronskian logarithm, whose weight layers follow from the derivative expansion of the oscillator trace.

\section{Checks from the local pole equations}\label{sec:intrinsic}
\subsection{Degrees one and two}
At low degree the local pole equations can be solved directly. Write
\[
 H=-\partial_x^2+x^2+(\beta^2-1/4)x^{-2}-2\partial_x^2\log P(x^4),\qquad P(0)\ne0.
\]
We can classify all admissible monic $P$ through degree two at every complex momentum. In degree one the unique candidate is $z-(\beta^2-1)$. In degree two the only candidates are
\[
 z^2-2\beta(\beta\pm3)z+\beta^2(\beta\pm3)(\beta\mp1).
\]
Keep candidates with nonzero constant term and distinct roots. They agree with the two partition Wronskians (and the one degree-one Wronskian). This establishes the unrestricted count in these degrees.

Indeed a root of multiplicity $r$ produces local coefficient $2r/(x-x_0)^2$ in the potential. Integral exponents require $2r=s(s+1)$, which excludes a double root. At a simple root the exponents are $-1,2$. The single resonant Frobenius equation for a log-free solution at every energy requires and suffices that the derivative of the regular part of the potential vanish at $x_0$. For $A=x_0^4$, the other three poles on that orbit contribute $\sum_{\rho^4=1,\rho\ne1}(1-\rho)^{-3}=-3/8$. An additional orbit $B$ contributes $x^3\partial_x^3\log(x^4-B)=8A(A^2+12AB+3B^2)/(A-B)^3$. Thus the equation on $A$ is $A-\beta^2+1=0$ in degree one. In degree two it reads
\[
 A-\beta^2+1-\frac{8A(A^2+12AB+3B^2)}{(A-B)^3}=0,
\]
together with its interchange. Set $S=A+B$, $d=A-B\ne0$. The sum and difference give
\[
 S-2\beta^2+18=24 S^2/d^2,\qquad d^4+24Sd^2-32S^3=0 .
\]
In particular $S\ne0$. With $u=S^2/d^2$ these reduce to $S=32u^2-24u$ and $(4u-3)^2=\beta^2$. Recovering $AB=(S^2-d^2)/4$ yields exactly the displayed candidates. Reversing the equations proves sufficiency wherever the roots are distinct and nonzero.

\subsection{The square-free locus and the triple root} Fix the BLZ degree $N$. An independent argument covers the entire locus where the roots are simple. The intrinsic locus of monic polynomials $P$ in parameter--coefficient space is constructible: stratify the finitely many root multiplicity patterns of $P(x^4)$, impose distinctness and nonzero locations, and use the finite odd-coefficient equations of the local criterion. Projection from ordered roots preserves constructibility (Chevalley's theorem). The canonical degree-$N$ polynomials with nonzero constant term form a finite union of restricted algebraic graphs in $\beta$, by \cite[Theorems~2.2 and 5.12]{MR2026}. The momentum image of the difference is constructible as well.

For $\beta=\ell+1/2$, $\ell\ge0$ an integer, the origin has centrifugal coefficient $\ell(\ell+1)$ and an even regular part. The origin then has trivial monodromy by the same local criterion (and is ordinary for $\ell=0$). Oblomkov's global theorem therefore identifies the potential with a Hermite--Wronskian oscillator \cite{Oblomkov1999}. The Hermite seeds of even and odd degrees are respectively proportional to $e^{-x^2/2}\widehat L_n^{(-1/2)}(x^2)$ and $xe^{-x^2/2}\widehat L_n^{(1/2)}(x^2)$. Thus this is already a two-list radial construction at oscillator base momentum $1/2$, up to the oscillator constant. Removing the origin factor gives the original reduced momentum up to sign, and \cite[Theorem~5.12(VI)]{MR2026} imposes the BLZ partition condition. The constructible exceptional image misses infinitely many half-integers. A constructible subset of the complex affine line is finite or cofinite, so this exceptional image is finite for each fixed $N$.

In fact each fixed-momentum intrinsic fiber is finite. If its roots were unbounded, choose a sequence, scale the nonzero poles $p_i$ of $P(x^4)$ by their common maximum modulus $L\to\infty$, pass to a subsequence of fixed multiplicities $r_i$, and choose the full cluster of poles tending to a common nonzero scaled limit. The first odd Laurent condition at each pole reads
\[
 2p_i-2(\beta^2-1/4)p_i^{-3}-4\sum_{l\ne i}r_l(p_i-p_l)^{-3}=0 .
\]
Sum over the cluster with weights $r_i$. Internal interactions cancel in pairs, and interactions outside are $O(L^{-3})$. The first term has order $L$ with nonzero leading coefficient, a contradiction. Bounded roots bound all polynomial coefficients. A bounded constructible subset of complex affine space is finite: its Euclidean closure equals its affine Zariski closure, and a compact affine algebraic set is zero-dimensional. 

Near a square-free $P$ use one representative $p_i$ of each fourth-root orbit. There are $N$ independent coordinate variables for the roots, plus $\beta$, and just one rational local condition per orbit. The other three conditions follow by rotation. On the open locus the denominators are units. By the dimension bound for an ideal generated by $N$ elements in a smooth $(N+1)$-dimensional space, every local component has dimension at least one. The fixed-momentum fibers are finite, so each component dominates the momentum line. Its generic points belong to the canonical graphs by the preceding cofinite result. Those graphs are closed on the nonzero-constant open set, hence contain the entire square-free locus. Multiple-root strata have additional odd-coefficient conditions; the dimension argument alone does not extend to them.

For a single fourth-root orbit of multiplicity $r=s(s+1)/2$ at $x^4=A\ne0$, put $B=\beta^2-1/4$. The first local condition gives $A=B-3r/4$. If $s\ge2$, the cubic Taylor coefficient gives $B=7r/16$. If $s\ge3$ the fifth gives $B=-17r/64$, which is incompatible. These follow by summing $(1-\rho)^{-k}$ over $\rho\in\{-1,i,-i\}$ for $k=3,5,7$, yielding $-3/8,-7/32,17/128$. The only nonsimple example with one orbit is therefore $P(z)=(z+15/16)^3$ at $\beta=\pm5/4$. The threefold root is realized by the elementary Wronskian for $(1,1,1)$ at $+5/4$, or $(3)$ at $-5/4$. Together with the square-free argument this settles degree three independently of the full classification proof.

\section{Macroscopic moment limits}\label{Sec:Limits}
The weight filtration determines how the root moments scale with a large Young diagram. Shifted power sums are natural coordinates for this passage from partitions to continuous profiles \cite{IO2002,Biane1998}. For nonzero limiting area, the bounded width and height assumptions give the balanced-diagram regime used in character estimates \cite{RS2008}. Here the finite polynomial identities give fixed-order limits directly, without requiring heat-trace estimates uniform in the partition. Write
\[
\mathcal S_k^{(r)}=\operatorname{gr}_{2k+2-2r}S_k,
\]
with a missing layer understood to be zero. The first two layers are given by \eqref{blz:blz-leading} and \eqref{blz:blz-correction}.

\begin{theorem}\label{blz:profile-limit}
Let $L\to\infty$ and let $\lambda^{(L)}$ have at most $CL$ rows, each of length at most $CL$, for a fixed $C$. Suppose
\[
\begin{gathered}
f_L(s)=L^{-1}\lambda^{(L)}_{\lfloor Ls\rfloor+1}\longrightarrow f(s)\quad\text{in }L^1(0,\infty),\\
\vartheta_L=\frac{\beta_L}{L}\longrightarrow\vartheta\in\mathbb C.
\end{gathered}
\]
Define
\begin{equation}\label{blz:profile-moments}
m_j[f]=\int_0^\infty\bigl((f(s)-s)^{j-1}-(-s)^{j-1}\bigr)\,ds,\qquad A=m_2[f].
\end{equation}
For every fixed $k\ge1$,
\begin{equation}\label{blz:scaled-moment-limit}
\begin{gathered}
L^{-2k-2}S_k(\lambda^{(L)},\beta_L)\longrightarrow s_k[f,\vartheta],\\
s_k[f,\vartheta]:=\mathcal S_k^{(0)}(m_2[f],m_3[f],\ldots,\vartheta).
\end{gathered}
\end{equation}
The error is
\begin{equation}\label{blz:profile-error}
O_k\bigl(\|f_L-f\|_1+|\vartheta_L-\vartheta|+L^{-2}\bigr),
\end{equation}
with a constant depending on $k$, $C$ and a bound for $\vartheta_L$. If $A>0$, the roots $z_a^{(L)}$, counted with multiplicity, satisfy
\begin{equation}\label{blz:normalized-moment-limit}
\frac{1}{|\lambda^{(L)}|}\sum_a\left(\frac{z_a^{(L)}}{L^2}\right)^k\longrightarrow\frac{s_k[f,\vartheta]}{A}.
\end{equation}
\end{theorem}

\begin{proof}
At the midpoints $s_i=(i-1/2)/L$, the shifted power sums give
\begin{equation}\label{blz:discrete-profile-moments}
\begin{split}
m_j^{(L)}&:=L^{-j}p_j(\lambda^{(L)})\\
&=\frac1L\sum_i\bigl((f_L(s_i)-s_i)^{j-1}-(-s_i)^{j-1}\bigr).
\end{split}
\end{equation}
On each interval of length $L^{-1}$, the profile $f_L$ is constant. The common height and width bounds give uniformly bounded second derivatives of the integrand on these intervals, for each fixed $j$. Summing the midpoint errors gives $O_j(L^{-2})$. The integrand is also uniformly Lipschitz in the profile value, whence
\[
m_j^{(L)}=m_j[f]+O_j\bigl(\|f_L-f\|_1+L^{-2}\bigr).
\]
The sharp weight bound, weight parity and vanishing at the empty partition give the finite identity
\begin{equation}\label{blz:profile-layer-expansion}
L^{-2k-2}S_k=\sum_{r=0}^{k}L^{-2r}\mathcal S_k^{(r)}(m^{(L)},\vartheta_L).
\end{equation}
All its polynomial arguments remain bounded. Taking the limit proves \eqref{blz:scaled-moment-limit}, and polynomial Lipschitz bounds give \eqref{blz:profile-error}. Finally, $|\lambda^{(L)}|/L^2=m_2^{(L)}\to A$, yielding \eqref{blz:normalized-moment-limit}.
\end{proof}

The theorem concerns each fixed holomorphic moment. Such moments do not determine a measure on the complex plane: the point mass at zero and the uniform measure on the unit circle have identical positive holomorphic moments. A limiting zero distribution would require additional control of tightness and root locations.

The first two terms in \eqref{blz:profile-layer-expansion} give the uniform expansion
\begin{equation}\label{blz:discrete-correction}
\begin{split}
L^{-2k-2}S_k
={}&\mathcal S_k^{(0)}(m^{(L)},\vartheta_L)\\
&+L^{-2}\mathcal S_k^{(1)}(m^{(L)},\vartheta_L)+O_k(L^{-4}).
\end{split}
\end{equation}
This expansion is relative to the actual discrete profile and parameter. Their approach to the limit can introduce larger corrections. For example, keeping a nonzero $\beta$ fixed gives $\vartheta_L=\beta/L$, which can contribute at order $L^{-1}$. The correction for a specified family must therefore include both the lower-weight layer and the changes in its normalized arguments.

For exact rectangles, fix $a,c\in\mathbb Q_{>0}$ and let $L\to\infty$ through positive integers for which $aL,cL\in\mathbb N$. Set
\[
 \lambda^{(L)}=((aL)^{cL}),\qquad \beta_L=\vartheta L.
\]
The profile moments are
\begin{equation}\label{blz:rectangle-profile}
m_j=\frac{a^j-(a-c)^j+(-c)^j}{j},\qquad A=ac.
\end{equation}
Midpoint Euler--Maclaurin gives, for fixed $j\ge4$,
\begin{equation}\label{blz:rectangle-midpoint}
m_j^{(L)}=m_j-\frac{(j-1)(j-2)}{24L^2}m_{j-2}+O_j(L^{-4}),
\end{equation}
while the formulas for $j=2,3$ are exact. Indeed, for $g(s)=(a-s)^{j-1}-(-s)^{j-1}$, the first midpoint error is $-[g'(c)-g'(0)]/(24L^2)$, and the endpoint difference equals $(j-1)(j-2)m_{j-2}$. Substitution into \eqref{blz:discrete-correction} gives
\begin{equation}\label{blz:rectangle-correction}
\begin{gathered}
L^{-2k-2}S_k=s_k[f,\vartheta]+L^{-2}\Delta_k(m,\vartheta)+O_k(L^{-4}),\\
\begin{aligned}
\Delta_k(m,\vartheta)
={}&\mathcal S_k^{(1)}(m,\vartheta)\\
&-\frac1{24}\sum_{j=4}^{2k+2}(j-1)(j-2)m_{j-2}\partial_{p_j}\mathcal S_k^{(0)}(m,\vartheta).
\end{aligned}
\end{gathered}
\end{equation}
Thus the first rectangular correction combines the layer in \eqref{blz:blz-correction}, including the lower-weight core terms, with a universal midpoint correction. For arbitrary real slopes $a,c>0$, integer widths and heights can instead be chosen with ratios converging to $a,c$. In that case \eqref{blz:discrete-correction} remains valid in the actual discrete coordinates, but the drift of those ratios must also be included in \eqref{blz:rectangle-correction}, since ordinary rounding can introduce an $O(L^{-1})$ term.

For these profiles the leading moments have a simple algebraic input. The graded conjugate two-quotient map annihilates the odd Hermite generators, while for even $j$,
\[
\overline B_\vartheta^{\mathrm{BLZ}}(p_j)=\frac{(\vartheta+2a)^j+(\vartheta-2c)^j-(\vartheta+2a-2c)^j}{j}.
\]
Define
\begin{equation}\label{blz:rectangle-series}
\begin{split}
R(v)&=\frac12\bigl(\sqrt{1-4v}+\sqrt{1+4v}\bigr),\\
F_{a,c,\vartheta}(u)
&=R((\vartheta+2a)u)+R((\vartheta-2c)u)\\
&\quad-R((\vartheta+2a-2c)u),
\end{split}
\end{equation}
where each square root is its formal expansion with constant term one. Equation~\eqref{blz:blz-leading} becomes
\begin{equation}\label{blz:rectangle-all-moments}
s_k[f,\vartheta]=-\frac{[u^{2k+2}]F_{a,c,\vartheta}(u)^{4k+2}}{2^{2k+4}(4k+1)(4k+2)}.
\end{equation}
To see the substitution directly, take the even part of
\[
\sum_{j\ge1}\binom{2j-2}{j-1}\frac{v^j}{j}=\frac{1-\sqrt{1-4v}}{2}.
\]
The three terms in the graded quotient map then give precisely \eqref{blz:rectangle-series}. Formula~\eqref{blz:rectangle-all-moments} determines every fixed rectangular moment by a finite coefficient extraction.

For example,
\begin{equation}\label{blz:rectangle-first-moment}
\frac{s_1[f,\vartheta]}{ac}=\vartheta^2+3\vartheta(a-c)+2(a-c)^2-ac.
\end{equation}
For the exact rectangular family, this is also the exact value of $S_1/(|\lambda^{(L)}|L^2)$ at every allowed $L$: the $-acL^2/4$ correction to $p_4$ cancels the $p_2/2$ term in $S_1$. For squares, $a=c=1$, the first three limits are
\begin{equation}\label{blz:square-moments}
\begin{aligned}
s_1&=\vartheta^2-1,\\
s_2&=(\vartheta^2-1)(\vartheta^2-6),\\
s_3&=(\vartheta^2-1)(\vartheta^4-37\vartheta^2+57).
\end{aligned}
\end{equation}
The geometry of Hermite--Wronskian zeros and its relation to Young diagrams were studied in \cite{FHV2012}. More detailed large-degree asymptotics are available for generalized Hermite and rational Painlev\'e-IV families \cite{Buckingham2020,MasoeroRoffelsen2021,BuckinghamMiller2022}. The present moment limits apply to arbitrary bounded limiting profiles, and the same polynomial filtration supplies their first discrete correction.

\acknowledgments

\paragraph{Use of generative AI.}
OpenAI ChatGPT was used to assist with literature organization, manuscript
preparation, and the exploration and checking of mathematical arguments.
The author reviewed the AI-assisted material and takes full responsibility
for the manuscript.

\paragraph{Funding.}
No funds, grants, or other support were received.

\paragraph{Competing interests.}
The author has no relevant financial or non-financial interests to disclose.

\paragraph{Author contributions.}
Ye Zhou: Conceptualization, Methodology, Formal analysis, Investigation,
Writing -- original draft, Writing -- review and editing.

\paragraph{Data availability.}
No empirical data were used.

\bibliographystyle{JHEP}
\bibliography{blz-references}

\end{document}